\documentclass[a4paper,11pt]{article}
\usepackage{jheppub}
\usepackage{comment}
\newcommand{\Tr}{\mathrm{Tr}}
\newcommand{\rd}{\mathrm{d}}
\usepackage{xcolor}

\title{A perturbation theory miracle: \\ brute force tests of holographic duality}

\author[]{Mark Van Raamsdonk,}
\author[]{Alejandro Vilar L\'opez}
\affiliation{Department of Physics and Astronomy, University of British Columbia, \\
6224 Agricultural Road, Vancouver, B.C.\ V6T 1Z1, Canada}

\emailAdd{mav@phas.ubc.ca}
\emailAdd{alejandro.vilarlopez@ubc.ca}

\abstract{In this letter, we describe a direct test of holographic duality in the context of the polarized IKKT matrix model. We introduce a precise conjecture relating supergravity observables computed in a specific saddle to matrix model correlators restricted to a Lefschetz thimble associated with the corresponding matrix model saddle. On the gravity side, we holographically compute two, three, and four-point functions in a one-parameter family of solutions by numerically solving coupled PDEs describing fluctuations on the gravity background. For the two point functions, we find a localization-based technique to compute them on the matrix model side and prove that the results match the supergravity calculation exactly. For the three and four-point functions that probe the non-linear structure of gravity, we are not aware of any localization or SUSY technique to compute them in the matrix model so we resort to brute force. We perform seven to eleven loop perturbative calculations and
introduce an improved perturbation theory that employs a Pad\'e approximation based on a physical coupling. For the two-point functions, the improved perturbation method agrees with the exactly known result over a range of couplings {\it hundreds of times larger} than the bare perturbative series. For the three and four-point functions, applying the improved perturbative result in an appropriate large $N$ limit gives a remarkable quantitative match with supergravity. Including $\alpha'$ corrections to the supergravity result, the results for the four point function match between the matrix model and gravity to within $1\%$ over the entire range $0.1 < \lambda < 10$ of 't Hooft coupling.}

\begin{document}

\maketitle
\flushbottom

\section{Introduction}
\label{sec:Intro}

The polarized IKKT model \cite{Ishibashi:1996xs,Bonelli:2002mb,Hartnoll:2024csr,Komatsu:2024bop,Komatsu:2024ydh,Chou:2025rwy,Hartnoll:2025ecj,DHoker:2026eox,Najafian:2026wld} represents an example of holographic duality where the gravity theory is Euclidean type IIB string theory defined on a class of geometries whose string frame asymptotic geometry is a point \cite{Najafian:2026wld}, and where the non-gravitational side of the duality is a matrix integral. In this letter, we formulate a precise conjecture for the supergravity limit of this duality, prove the conjecture for a class of two-point functions, and provide direct numerical evidence that the conjecture holds for  three-point functions and four point functions. 

The polarized IKKT model is a matrix integral over ten Hermitian $N \times N$ bosonic matrices and sixteen Hermitian $N \times N$ fermionic matrices, with $U(N)$ symmetry, $SO(3) \times SO(7)$ bosonic global symmetry, and 16 supersymmetries, with action\footnote{Here, $I = 1\dots 10$, $i=1 \dots 3$, and $p = 4 \dots 10$.}
\begin{equation}
S_\omega=\Tr\left(-\frac14[X_I,X_J]^2
-\frac{i}{2}\bar\psi\Gamma^I[X_I,\psi]
+\frac{\omega^2}{3}X_iX_i
+\frac{\omega^2}{9}X_p X_p
+i\frac{8\omega}{9}\epsilon_{ijk}X_iX_jX_k
-\frac{\omega}{3}\bar\psi\Gamma^{123}\psi\right) .
\label{eq:action}
\end{equation}
See \cite{Komatsu:2024bop} for the fermion conventions and supersymmetry transformations. The model depends on a single dimensionless parameter $\omega$ (together with $N$). The matrix integral has supersymmetric saddles $X_i = \omega L_i, X_p = 0$ where $L^i$ are $SU(2)$ generators in any $N$-dimensional representation $\mathcal{R}$. 

For each representation $\mathcal{R}$, there is a corresponding saddle $\mathcal{M}_\mathcal{R}$ of the gravity theory, solving the Euclidean type IIB supergravity equations with the leading asymptotic behavior of the near-field $N$ D-instanton solution, together with additional asymptotic fields encoding the polarization deformation. For each supergravity saddle $\mathcal{M}_\mathcal{R}$, one can compute correlators of BPS operators by an extension of standard AdS/CFT technology \cite{Maldacena:1997re,Gubser:1998bc,Witten:1998qj} where the generating function of connected correlators is equal to the supergravity action deformed by sources. 

\begin{figure}
    \centering
    \includegraphics[width= 0.95\linewidth]{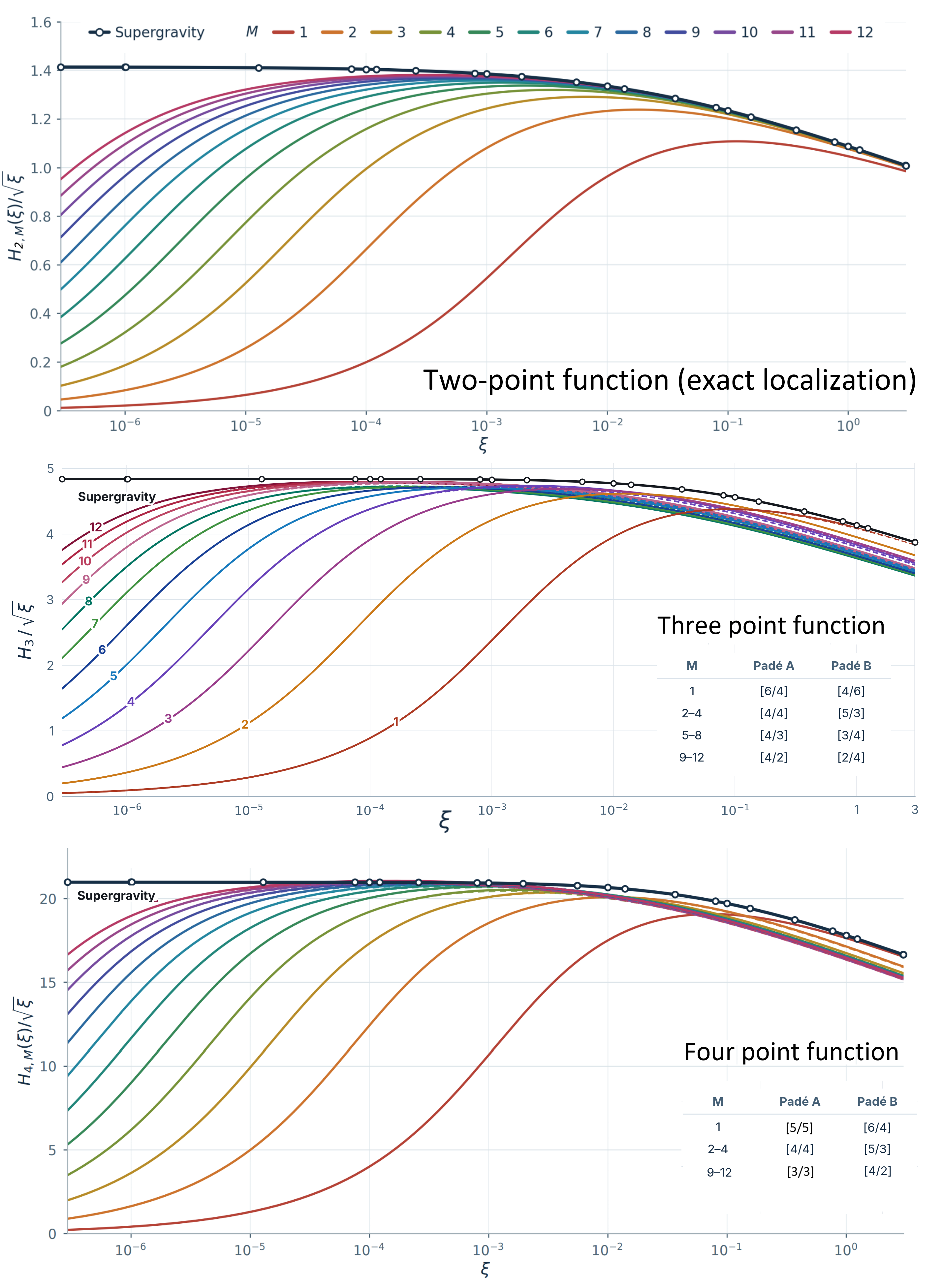}
    \caption{Comparison of supergravity two, three and four point functions with two-point function localization results direct 7+ loop matrix model perturbative calculations for three and four point functions. The perturbative graphs Pad\'e approximations based on a physical coupling.}
    \label{fig:threefour}
\end{figure}

On the matrix model side, the partition function and a class of special correlation functions can be computed via supersymmetric localization \cite{Hartnoll:2024csr,Komatsu:2024ydh}. The result is precisely a sum of contributions associated with the various saddles. It is natural to expect that the term corresponding to a saddle $\mathcal{R}$, in an appropriate large $N$ limit, matches with the supergravity result for the corresponding saddle; this has been demonstrated for various quantities \cite{Najafian:2026wld}.

For more general correlators, it is less obvious how to identify a precise contribution from a specific saddle that can be compared with the corresponding supergravity result. Building on our previous observations in \cite{Najafian:2026wld}, we propose here that the supergravity correlators of BPS operators obtained from the saddle $\mathcal{M}_\mathcal{R}$ correspond to a large $N$ limit of matrix model correlators restricted to a specific complex integration contour passing through the corresponding saddle in the matrix model. The contour is the ``Lefschetz thimble'' associated to this saddle.

As a specific example, we focus on the representation $\mathcal{R}_{n,M}$ corresponding to $n$ copies of the $M$-dimensional irreducible representation, where $N= nM$. The physics of the matrix model around this saddle corresponds to a $U(n)$ non-commutative gauge theory on a fuzzy sphere with an angular momentum cutoff at $2J + 1 = M$. The effective 't Hooft coupling for this saddle is $\lambda = n/(\omega^4 M)$. The corresponding supergravity solutions form a family $\mathcal{M}_\xi$ depending on a single parameter $\xi = n/(\omega^4 M^5) = \lambda M^4$ \cite{Komatsu:2024bop,Najafian:2026wld}. Correlators of BPS operators computed by analyzing supergravity fluctuations around $\mathcal{M}_\xi$ are functions only of $\xi$ after normalization by appropriate powers of $n$ and $M$. 

We consider correlators involving the BPS operator $\hat{\mathcal{O}}_{IJ} = (\Tr(X_I X_J) - {1 \over 10}\delta_{IJ} \Tr(X_K X_K))/N$. For $k$ operators of this type, we predict that taking the large $n$ limit, followed by the large $M$ limit of a connected correlator at fixed $\xi$, restricted to the thimble associated the $(n,M)$ saddle should give a function only of $\xi$ that can be computed via supergravity:
\begin{equation}
\lim_{M\to\infty}\lim_{n\to\infty}
\left(\frac nM\right)^{3k/2-2}
\langle \hat{O}_1\cdots \hat{O}_k\rangle_{(n,M)}^{conn}
=\mathcal F^{\mathrm{IIB}}_{\hat{O}_1\cdots \hat{O}_k}(\xi).
\label{eq:supergravity-limit}
\end{equation}

In this paper, we test this conjecture in detail. For one point functions, we show that the localization result exactly matches the supergravity result. For two-point functions, we introduce a new localization-based technique that again allows an exact calculation and again prove an exact match with supergravity. For higher-point functions, we perform high-order direct matrix model calculations, taking the large $n$ limit directly by focusing on planar diagrams and calculating for increasing values of $M$ at fixed $\xi$. We find evidence that the bare perturbation series has a finite radius of convergence that increases with $M$ but limits to 't Hooft coupling $\lambda_{max} \sim 0.001419$ (at least for a specific two-point function). Thus, the bare perturbative series ceases to be valid long before agreement with supergravity would be expected. However, by introducing a physical coupling based on the width of an eigenvalue distribution compared to its width in a Gaussian model and considering a Pad\'e approximation based on this coupling, the useful range of perturbation theory is greatly extended. For large but not too large 't Hooft coupling, the seven-loop perturbative results for larger values of $M$ match supergravity predictions at accuracies of less than one percent over a wide range of $\xi$ values (see Figures \ref{fig:threefour}, \ref{fig:H32percent}, and \ref{fig:H42percent}). Using the recently completed leading $\alpha'$ corrections to the type IIB supergravity action \cite{Herderschee:2026aub}, we are also able to find leading $\alpha'$ corrections to the gravity correlation functions we consider. These extend the range of $\lambda$ over which the matrix model and gravity calculations agree. For example, the matrix model and gravity four point functions are within $0.57\%$ or $0.8\%$ respectively over the entire range $0.1 < \lambda < 10$ of 't Hooft coupling (Figure \ref{fig:alphaprime}), for the $[4/2]$ and $[3/3]$ Pad\'e approximants based on the physical coupling.

Here's the outline for the rest of the paper: in section \ref{sec:Dictionary}, we describe our proposed holographic correspondence between specific supergravity saddles and specific integration contours for the matrix model. We describe the holographic dictionary for correlators in this context. In section \ref{sec:MatrixModelCorrelators}, we introduce the specific correlation functions that we study and describe the exact localization results for the one and two point functions. In section \ref{sec:SupergravityCalculations}, we describe the supergravity calculations for the correlators, showing that the one and two point functions match the matrix model calculations exactly. In section \ref{sec:ImprovedPerturbationTheory}, we describe the multi-loop perturbative calculations for the three and four point functions and the improved perturbation theory method that allows us to directly match perturbative calculations with supergravity results with surprising accuracy. In section \ref{sec:AlphaPrime}, we describe the leading $\alpha'$ corrections to the gravity calculations and show how these extend the range of agreement with the matrix model to smaller values of the 't Hooft coupling. We end in section \ref{sec:Discussion} with some future directions.

An associated technical archive \cite{Github} includes details for all calculations and derivations, plus code and results for all relevant numerical calculations.

\section{A proposed dictionary}
\label{sec:Dictionary}

\subsection{BPS multiplets}

As in more familiar examples of AdS/CFT, the asymptotic fields in a supergravity solution are in one-to-one correspondence with half-BPS single-trace operators in the matrix model. The structure of these multiplets for the undeformed IKKT model was studied in \cite{Kitazawa:2002Vertex,Iso:2004Wilson,Ciceri:2025maa,Ciceri:2025wpb}, and more recently \cite{Ciceri:2026bpf} determined how the lowest BPS multiplet is modified by the polarization deformation. For our purposes, we will only need a subset of the operators in this classification.

The BPS multiplets can be conveniently constructed starting from operators 
\begin{equation}
\mathcal{B}_n(u) = \Tr(Z^n) \, , \qquad Z = u^I X_I \, , \qquad u \in \mathbb{C}^{10} \, , \; u^2 = 0 \, .
\end{equation}
These are annihilated by half the supersymmetry generators. Indeed, the supersymmetry variation of $Z$ is proportional to $\delta_\epsilon  Z \propto \bar{\epsilon} \, u^I \Gamma_I \psi$,
which vanishes for an eight-dimensional space of supersymmetry parameters for null $u$. As the supersymmetry transformations of the bosonic matrices are unchanged by the polarization deformation, this observation applies equally well to the undeformed and polarized IKKT models. The remaining operators in the multiplet are obtained by acting with the other eight supersymmetry generators on the seed above. The equations of motion give on-shell relations between operators at different levels. 

Varying $u$, we span the space of single-trace operators obtained by contracting $\Tr( X_{I_1} \cdots X_{I_n})$ with symmetric traceless tensors. Here, we will be interested in the lowest nontrivial seed, the quadratic case $n=2$, for which the corresponding operators transform in the $\mathbf{54}$ of $SO(10)$. Decomposing these under the $SO(3)\times SO(7)$ symmetry of the polarized model, we have independent operators
\begin{equation}
\begin{gathered}
\mathcal{O}_{ij} = \Tr\left(X_i X_j - \frac{1}{3}\delta_{ij} X_k X_k\right) \, ,
\qquad
\mathcal{O}_{pq} = \Tr\left(X_p X_q - \frac{1}{7}\delta_{pq} X_r X_r\right) \, ,
\\[4pt]
\mathcal{O}_{ip} = \Tr(X_i X_p) \, ,
\qquad
\mathcal{O}_2 = \frac{1}{3}\Tr(X_i X_i)
              - \frac{1}{7}\Tr(X_p X_p) \, .
\end{gathered}
\label{quadraticBPS}
\end{equation}
in the $(\mathbf{5}, \mathbf{1})$, $(\mathbf{1}, \mathbf{27})$, $(\mathbf{3}, \mathbf{7})$ and $(\mathbf{1}, \mathbf{1})$ of $SO(3) \times SO(7)$. The additional quadratic operator $\Tr(X_I X_I)$ is non-BPS and does not have a corresponding asymptotic supergravity field. 

We will refer to the operators in \eqref{quadraticBPS} as quadratic BPS operators, keeping in mind that, since the supersymmetries preserved by $\mathcal B_2(u)$ depend on $u$, individual components need not preserve any supersymmetry. In this paper, we will consider one-, two-, three- and four-point functions of these operators on both sides of the duality.

\subsection{Supergravity correlators}

We would now like to understand how to compute correlators of the operators \eqref{quadraticBPS} using supergravity. The correspondence between the lowest BPS multiplet of the IKKT model and fluctuations of type IIB supergravity about the near-horizon D-instanton solution was studied in \cite{Ciceri:2025maa,Ciceri:2025wpb}, where a consistent truncation to a one-dimensional maximal supergravity theory was constructed. More recently, the authors of \cite{Ciceri:2026bpf} studied fluctuations about a supersymmetric background with the asymptotics appropriate to the polarized model and, by analyzing the action of supersymmetry on the asymptotic data, proposed an identification of the sources for the operators in this multiplet.

Here, we will follow a different approach, working directly in ten-dimensional supergravity. We will identify the sources by considering the coupling of D-instantons to background supergravity fields, and the corresponding expectation values by studying the asymptotic variation of the supergravity action. While we will restrict our attention to the quadratic operators in \eqref{quadraticBPS}, the same argument for identifying sources applies to the seeds of the higher $n$ BPS multiplets introduced above.

\paragraph{Sources.}
We use the conventions of \cite{Najafian:2026wld}, introducing dimensionless Cartesian coordinates $x^I$ in the asymptotic region, in terms of which the Einstein-frame metric approaches \cite{Ooguri:1998DInst}
\begin{equation}
\rd s_E^2 = \sqrt{2\pi} \alpha' \omega^2 \, \rd x^I \rd x^I + O(r^{-6}) \, .
\label{background}
\end{equation}
The coordinates $z$ and $\rho$ used in \cite{Najafian:2026wld} are related to
these by $z^2=x_ix_i$ and $\rho^2=x_px_p$, and $r^2 = z^2 + \rho^2$.

To understand the identification of sources in the matrix model with asymptotic supergravity fields, consider first a collection of D-instantons in flat space. Separating off a small fraction of these as probe D-instantons, we have two pictures, the low action physics can be described either by the unpolarized IKKT model or by the probe D-instantons in the D-instanton geometry giving the dual description of the physics for the remaining branes. 
Next, we consider turning on weak background fields in the original picture, taking these to be homogeneous polynomials in the coordinates satisfying the linearized supergravity equations. The effect on the D-instanton action is given by the general results  \cite{Taylor_IV_2000,Myers_1999} for the action of multiple D-branes in weak background fields. In particular, the action will receive a deformation $S \to S + J \mathcal{O}$. In the dual picture, we have a modified interior geometry but we expect that the leading asymptotic geometry (which was originally flat space for the D-instanton solution) should now be modified to include the background fields added in the original picture. The leading action for the probe D-instantons in this asymptotic region should be the same in both pictures once the coordinates are properly identified.

For our investigations, we consider the specific field combination $W = e^{-\Phi} - C_0$; this appears in the action for a single D-instanton as 
\begin{equation}
S_{-1}(\hat{x}) = 2 \pi \left( e^{-\Phi(\hat{x})} - C_0(\hat{x}) \right) \equiv 2 \pi W(\hat{x}) \, .
\end{equation}
For $W$ equal to a homogeneous polynomial in the coordinates $\hat{x}^I$
\begin{equation}
W(x) = W_{I_1 \cdots I_n} \hat{x}^{I_1} \cdots \hat{x}^{I_n}
\end{equation}
the field equations impose tracelessness on $W$. For a single D-instanton, the action is modified by 
\begin{equation}
\delta S = 2 \pi W_{I_1 \cdots I_n} \hat{x}^{I_1} \cdots \hat{x}^{I_n} \; .
\end{equation}
For multiple D-instantons, according to \cite{Taylor_IV_2000,Myers_1999}, the action is modified by 
\begin{equation}
\delta S = 2 \pi W_{I_1 \cdots I_n} \Tr(X^{I_1} \cdots X^{I_n}) \, .
\end{equation}
These are exactly the lowest level operators in the BPS multiplets we discussed in the previous section. In the D-instanton background, the corresponding modification of the asymptotic geometry is
\begin{equation}
\delta W(x) = \omega^n W_{I_1 \cdots I_n} x^{I_1} \cdots x^{I_n}
\end{equation}
where we have used that the coordinates in the D-instanton background (\ref{background}) and those corresponding to the matrix eigenvalues should be related by $\hat{x}^I = \omega x^I$ in order that the quartic commutator term for probe branes matches in the two pictures.\footnote{Writing $x^I\to cX^I$, the leading commutator-squared term in the non-Abelian DBI action is
\begin{equation*}
-\frac{2\pi c^4}{4(2\pi\alpha')^2}
e^{-\Phi}g^{(s)}_{IK}g^{(s)}_{JL}
\Tr\left([X^I,X^J][X^K,X^L]\right)
= -\frac{c^4\omega^4}{4}\Tr[X^I,X^J]^2 \, ,
\end{equation*}
where we used $g^{(s)}_{IJ}=e^{\Phi/2}g^{(E)}_{IJ}$ and the asymptotic form of the Einstein-frame metric. Thus, $c = 1/\omega$.} In conclusion we have related sources in the matrix model and modifications of the asymptotic fields as\footnote{One way to extend this dictionary to the remaining fields and BPS operators is to note that these other operators can be obtained by SUSY variations from the lowest ones we considered here. By identifying analogous SUSY variations in the geometry, and applying it to the $W$ perturbation associated with the scalar deformation, we can find the asymptotic deformation associated with the SUSY descendent sources.}
\begin{equation}
2 \pi \delta W(x) = J \omega^n T_{I_1 \cdots I_n} x^{I_1} \cdots x^{I_n} \qquad \Longrightarrow \qquad \delta S = J \, T_{I_1 \cdots I_n} \Tr(X^{I_1} \cdots X^{I_n}) \, ,
\end{equation}
where $T$ is symmetric and traceless. For the quadratic operators in \eqref{quadraticBPS}, the corresponding polynomials are
\begin{equation}
\begin{gathered}
\mathcal{O}_{ij} \; \longleftrightarrow \; x_i x_j - \frac{1}{3}\delta_{ij}z^2 \, ,
\qquad
\mathcal{O}_{pq} \; \longleftrightarrow \; x_p x_q - \frac{1}{7}\delta_{pq}\rho^2 \, , \\[4pt]
\mathcal{O}_{ip} \; \longleftrightarrow \; x_i x_p \, , \qquad \mathcal{O}_2 \; \longleftrightarrow \; \frac{1}{3}z^2-\frac{1}{7}\rho^2 \, .
\end{gathered}
\end{equation}

To understand which perturbations of $W$ are allowed and how to extract the corresponding expectation values, we look at the axion and dilaton kinetic terms in the Einstein-frame action, which take the simple form
\begin{equation}
\mathcal{I}_{\rm scal} = -\frac{1}{2\kappa_0^2} \int \rd^{10}x \sqrt{g}\left[ \partial e^{\Phi} \cdot \partial W + \frac{1}{2} e^{2\Phi} (\partial W)^2\right] \, ,
\label{eq:scalarAction}
\end{equation}
where $2\kappa_0^2=(2\pi)^7\alpha'^4$. In the asymptotic region, $e^{\Phi} \sim r^{-8}$ and $W \sim r^2$, so the second term is suppressed by six powers of $r$. Including the three-form contributions, the leading equations of motion are
\begin{equation}
\nabla^2 W = \frac{1}{2} |\rd C_2|^2 \, , \qquad \nabla^2 e^{\Phi} = 0 \, .
\end{equation}
Thus, while the background three-form flux accounts for the non-harmonic part of the quadratic potential in the polarized
model, perturbations of this potential at fixed $\omega$ must be harmonic.

\paragraph{Expectation values.}
The mixed kinetic term in \eqref{eq:scalarAction} indicates that the responses to sources in $W$ are encoded in $e^{\Phi}$. Consider an additional quadrupole perturbation of $W$ about the polarized background, and the quadrupole component of the dilaton in the perturbed solution,
\begin{equation}
W \supset \frac{\omega^2}{2\pi} J_{IJ} x^I x^J \, , \qquad
e^{\Phi} = \frac{96\pi N}{\omega^8 r^8} \left(1 + h_{IJ} \frac{x^Ix^J}{r^4} + \dots \right) \, ,
\label{eq:quadrupoles}
\end{equation}
where $J_{IJ}$ and $h_{IJ}$ are symmetric and traceless, and the leading coefficient of $e^{\Phi}$ is fixed by the total D-instanton charge \cite{Najafian:2026wld}. We will argue that $h_{IJ}$ contains the response to the perturbation $J_{IJ}$. We do it by evaluating the contribution of these modes to the variation of the on-shell action,
\begin{equation}
\begin{aligned}
\Theta_2 &= -\frac{\omega^8}{(2\pi)^5} \int_{S^9} \rd\Omega_9 \, r^9 \left(\partial_r e^{\Phi}\,\delta W + \partial_r W\,\delta e^{\Phi} \right) \big|_{\ell=2} \\
& = \frac{N \omega^2}{480} \left(10 h_{IJ}\delta J_{IJ} - 2 J_{IJ} \delta h_{IJ}\right) = \frac{N \omega^2}{40} h_{IJ}\delta J_{IJ} - \frac{N \omega^2}{240} \delta(J_{IJ} h_{IJ}) \, .
\end{aligned}
\label{eq:variationAction}
\end{equation}
Notice that the leading term in $\partial_r e^{\Phi}$ gives an apparently divergent contribution of order $r^2$ to the boundary variation. This vanishes upon integration over $S^9$ by orthogonality of the spherical harmonics, since at fixed $N$ and $\omega$ we vary only the traceless quadratic part of $W$. The perturbation of $W$ also induces perturbations of the metric and form fields. However, keeping their asymptotic sources and the fluxes specifying the saddle fixed, their contributions to the boundary variation either vanish as $r\to\infty$ or are exact variations of the same kind as the last term in \eqref{eq:variationAction}. Such exact variations must be cancelled by boundary terms for the action to be stationary under variations at fixed sources $J_{IJ}$. Using $\mathcal{I}_{\rm ren}=-\log Z$ and the source identification above, we thus obtain\footnote{A simple check of this result is provided by the multi-centered D-instanton solution \cite{Gibbons:1995vg}, for which $e^{\Phi} \propto \sum_a |x-x_a|^{-8}$ in the near-horizon limit. Expanding at large $r$, we find
\begin{equation*}
h_{IJ} = \frac{40}{N} \sum_a \left(x_a^I x_a^J - \frac{1}{10} \delta_{IJ} x_a^K x_a^K \right) \, ,
\label{OnePoint}
\end{equation*}  
in agreement with \eqref{eq:quadrupoleDictionary} for commuting matrices with eigenvalues $X_a^I = \omega x_a^I$.}
\begin{equation}
\left\langle \Tr(X_I X_J) - \frac{1}{10} \delta_{IJ} \Tr(X_K X_K) \right\rangle = \frac{N\omega^2}{40}h_{IJ} \, .
\label{eq:quadrupoleDictionary}
\end{equation}

The argument above leaves room for the usual contact-term ambiguities of holographic renormalization, since we are free to add finite functionals of the sources to the renormalized action (see \cite{Guglielmetti:2026IKKT} for a recent discussion of this.). In what follows, we will assume that no such terms contribute to the correlators we compute.\footnote{A possible argument supporting this is the following. Consider the classical scaling symmetry of type IIB supergravity discussed in \cite{Najafian:2026wld}, Eqs.~(3.17)--(3.19), with $c=L^{-6}$ so as to keep $N$ fixed. Under this transformation, $x^I\to Lx^I$, $\omega\to L^{-3/2}\omega$ and $W\to L^{-4}W$, so that $J_{IJ}\to L^{-3} J_{IJ}$. Since the classical action scales as $L^{-4}$, any finite counterterm respecting this scaling must take the form $F=\omega^{8/3}f(J_{IJ}/\omega^2)$. Requiring the coefficients of its expansion in the sources to remain regular as $\omega\to0$ (which is an extra assumption) would therefore exclude contributions to connected correlators of two or more operators.} The agreement with the matrix model results obtained below provides a nontrivial check of this assumption, although a proper justification would require a systematic analysis of holographic renormalization in these backgrounds.

\subsection{The thimble proposal}

The supergravity calculation described in the previous section computes a correlator in a particular geometry $\mathcal{M}_{\mathcal{R}}$, specified by the $SU(2)$ representation $\mathcal{R}$. In order to compare with a matrix model computation, we need to give a precise meaning to computing a correlator around the minimum associated with the same representation. While it is clear how to do this in perturbation theory, it is less clear what it means non-perturbatively. For the partition function and certain protected observables, supersymmetric localization naturally gives separate contributions associated with the different minima \cite{Komatsu:2024ydh}; in those cases, we can simply pick out the term corresponding to $\mathcal{R}$. But for unprotected correlators, we have to find a way to extract the relevant contribution. We will propose a prescription based on associating a particular integration contour in the (complexified) matrix space to each minimum. The protected observables will then provide a check of the construction.

Let us write $X_I=\omega Y_I$, so that the bosonic part of the action takes the form $S_B = \omega^4 V(Y)$. Given a representation $\mathcal{R}$, we propose that the appropriate integration contour is the Lefschetz thimble \cite{Witten:2010cx} associated with the minimum $Y_i=L_i$, $Y_p=0$. To describe this contour, we complexify the space of Hermitian matrices and consider the gradient flow of the real part of the action. Allowing for a phase $\theta$ of $\omega^4$, the flow equations read
\begin{equation}
\frac{\rd Y_I^a}{\rd\tau} = e^{-i\theta} \overline{\frac{\partial V}{\partial Y_I^a}}
\qquad \Longrightarrow \qquad
\frac{\rd V}{\rd \tau} = e^{-i\theta} \sum_{I,a} \left| \frac{\partial V}{\partial Y_I^a} \right|^2 \, ,
\label{eq:thimble-flow}
\end{equation}
where $Y_I^a$ are the components of $Y_I$ in an orthonormal basis of Hermitian matrices, and we have absorbed a factor of $|\omega^4|$ into the definition of the flow parameter. The Lefschetz thimble is obtained by taking all the flow lines that approach the minimum (or any of its $U(N)$ conjugates) as $\tau \to -\infty$. Notice that the imaginary part of the bosonic action $S_B = \omega^4 V$ remains constant along the thimble, while its real part increases along the flow.

It will be useful to give an equivalent description of this integration contour. Consider first the case of real positive $\omega^4$, and denote by $t_{\mathcal R}$ the value of $V$ at the minimum. Since the flow preserves the space of Hermitian matrices and the Hessian of $V$ restricted to this space is positive in all directions orthogonal to the gauge orbit of the minimum, the thimble coincides locally with the original contour of integration over Hermitian matrices. In particular, its intersection with the surface $V = t$, for $t$ slightly larger than $t_{\mathcal R}$, is just the boundary of a small neighborhood of the gauge orbit in the space of Hermitian matrices. We will denote this compact surface by $L_{\mathcal R}(t)$. We can then construct the rest of the thimble by following the evolution of $L_{\mathcal R}(t)$ under the gradient flow as we increase $t$.

There is, however, a subtlety in this construction. As we increase $t$, some of the flow lines may end at another saddle of the action. This gives rise to the Stokes phenomenon \cite{Witten:2010cx}, and we can avoid such trajectories by giving $\omega^4$ an infinitesimal imaginary part. From \eqref{eq:thimble-flow}, $V$ evolves along a straight line in the complex plane emanating from $t_{\mathcal R}$ at an angle $-\theta$ with the positive real axis. Equivalently, up to contour deformation, we can continue $L_{\mathcal R}(t)$ along a path $\gamma_{\mathcal R}$ in the complex $t$-plane, passing slightly above or below any critical values we encounter along the positive real direction.\footnote{After integrating out the fermions, the integrand is holomorphic in the complexified matrix variables for any polynomial insertion, so we are free to continuously deform the integration contour provided we control its behavior at infinity.} We make the same choice at every such value, corresponding to $\theta \to 0^{-}$ or $\theta \to 0^{+}$, respectively. At each step, $L_{\mathcal R}(t)$ is a compact integration cycle in the complex hypersurface $V(Y)=t$. We will denote the two choices of path by $\gamma_{\mathcal R}^{\uparrow}$ and $\gamma_{\mathcal R}^{\downarrow}$, and the corresponding integration contours swept out by $L_{\mathcal R}(t)$ by $\mathcal J_{\mathcal R}^{\uparrow}$ and $\mathcal J_{\mathcal R}^{\downarrow}$, respectively.

Our proposal for the contribution of the minimum associated with $\mathcal R$ to the partition function and the computation of correlators around this minimum is thus
\begin{equation}
Z_{\mathcal R}^{\sigma} = \int_{\omega \mathcal J_{\mathcal R}^{\sigma}} \rd X\,\rd \psi \, e^{-S_\omega} \, ,
\qquad
\langle \mathcal O \rangle_{\mathcal R}^{\sigma} = \frac{1}{Z_{\mathcal R}^{\sigma}} \int_{\omega \mathcal J_{\mathcal R}^{\sigma}} \rd X \, \rd \psi \, \mathcal O \, e^{-S_\omega} \, ,
\label{eq:thimble-prescription}
\end{equation}
where $\sigma=\uparrow,\downarrow$ specifies the choice of continuation, $\mathcal O$ can be any polynomial in the bosonic and fermionic matrices, and $\omega\mathcal J_{\mathcal R}^{\sigma}$ denotes the image of the contour $\mathcal J_{\mathcal R}^{\sigma}$ under the rescaling $X_I=\omega Y_I$. Since the two contours coincide in a neighborhood of the minimum, they give identical perturbative expansions around it. In general, however, we expect the choice of continuation to matter at the non-perturbative level.

We can now use localization results to check whether this prescription isolates the correct contribution for protected observables. Let $Z_{\mathcal R}^{\rm loc}[\mathcal O]$ denote the contribution associated with $\mathcal R$ to the localization formula with insertion $\mathcal O$ \cite{Komatsu:2024ydh}. We define $Z_{\mathcal R}^{\rm loc} = Z_{\mathcal R}^{\rm loc}[1]$, $\langle\mathcal O \rangle_{\mathcal R}^{\rm loc} = Z_{\mathcal R}^{\rm loc}[\mathcal O]/Z_{\mathcal R}^{\rm loc}[1]$. For any finite $N$ and any representation $\mathcal R$ of dimension $N$, we find
\begin{equation}
Z_{\mathcal R}^{\uparrow} = Z_{\mathcal R}^{\downarrow} = Z_{\mathcal R}^{\rm loc} \, ,
\qquad
\langle \mathcal O \rangle_{\mathcal R}^{\uparrow} = \langle\mathcal O\rangle_{\mathcal R}^{\downarrow} = \langle\mathcal O\rangle_{\mathcal R}^{\rm loc} \, ,
\label{eq:thimble-localization}
\end{equation}
where $\mathcal O$ is any gauge-invariant polynomial in $\phi=X_3-iX_{10}$. The agreement holds separately for each minimum, even if several minima have the same classical action.

The argument can be found in \cite{Github}. The observation that allows us to make the comparison is that we can apply localization in an arbitrarily small neighborhood of the minimum. This determines the integral over the surfaces of constant action introduced above for $t$ close to $t_{\mathcal R}$. Its continuation to larger $t$ gives the same result whichever way we go around the critical values, even though the integration cycles themselves can be different.

For unprotected observables, however, the choice of continuation can matter, as we illustrate with an explicit example in \cite{Github}. Since the two contours coincide near the minimum, the difference between the two values of a normalized correlator is exponentially small at large $\omega^4$ and fixed $N$. This suffices for the perturbative calculations we perform below. We conjecture that the choice of continuation is also irrelevant in the supergravity limit of \eqref{eq:supergravity-limit}. This expectation is motivated by the fact that the classical action barrier separating the minimum $\mathcal{R}_{n,M}$ associated with $n$ copies of the $M$-dimensional irreducible representation from the other minima is of order $\omega^4 M=n/\lambda$,\footnote{To see how this scale arises, consider a deformation involving just two of the $n$ copies, given by $Y_i=\mathbf{1}_2\otimes L_i^{(M)} +r\,\frac{\sigma_i}{2}\otimes\mathbf{1}_M$, where $\sigma_i$ are the Pauli matrices. As we vary $r$ from $0$ to $1$, the two copies of $\mathbf{M}$ are replaced by $\mathbf{M+1}\oplus\mathbf{M-1}$. The change in the action is $\Delta S_B=\omega^4 M(\frac34r^4-\frac43r^3+\frac12r^2)$, which reaches a maximum of $5\omega^4 M/324$ at $r=1/3$.} suggesting an exponential suppression already in the first step of the supergravity limit, in which we take $n\to\infty$ at fixed $M$ and $\xi$ (or $\lambda$). We have not established, however, that this suppression survives quantum corrections. For definiteness, when a choice is required we take the upper contour in the $t$-plane, keeping the prescription fixed for all insertions.\footnote{One could also average the two integration cycles. For observables for which the two answers are complex conjugates this gives a real result. The agreement with localization does not distinguish between these choices.}

One question we have not addressed here is how the contributions associated with the different minima are related to the original integral over all Hermitian matrices defining the polarized IKKT model. We discuss this further in Appendix~\ref{app:OriginalContour}.

\section{Matrix model correlators}
\label{sec:MatrixModelCorrelators}

In this section, we consider matrix model correlators of the quadratic half-BPS operators in (\ref{quadraticBPS}).

\paragraph{Localization calculations}

\begin{figure}
    \centering
\includegraphics[width=0.7\linewidth]{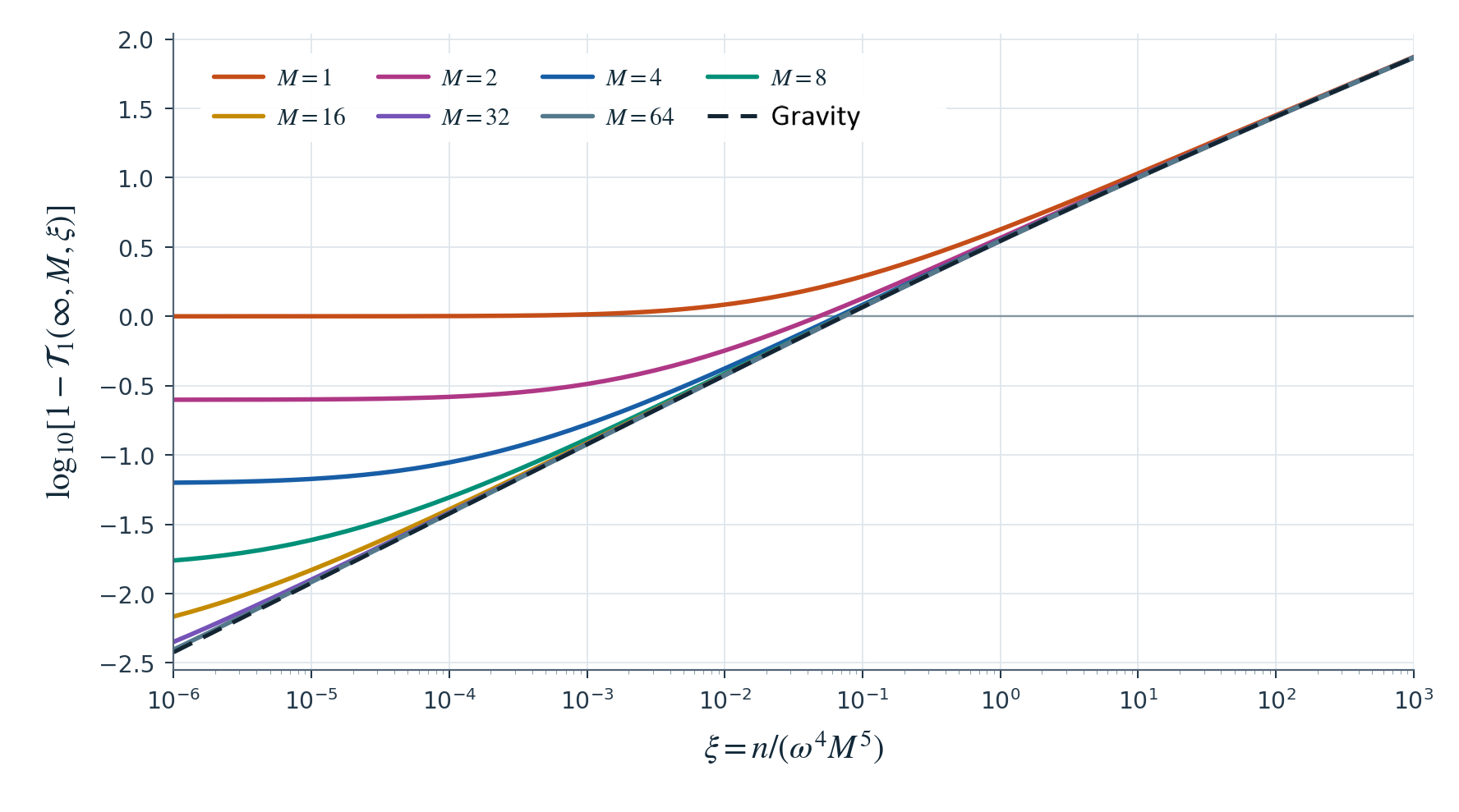}
    \caption{One point function ${\cal T}_1$ as a function of $\xi$ in the $(n,M)$ vacuum with $n$ taken to infinity (planar limit).}
    \label{fig:Tone}
\end{figure}

The supersymmetric localization deformation of the matrix model integral allows a direct calculation of observables built from the combination $\phi = X_3 - i X_{10}$. In \cite{Najafian:2026wld}, we computed explicitly the one-point function
\begin{equation}
{\cal T}_1 = {12 \over n M^3 \omega^2} \langle \Tr (\phi^2) \rangle_{(n,M)}  \; .
\label{oneloc}
\end{equation}
Here, the normalization has been chosen so that in the supergravity limit, this becomes a function only of $\xi$ that approaches 1 for $\xi \to 0$. Figure \ref{fig:Tone} shows the localization results for $\mathcal{T}_1$ as a function of $\xi$ for various $M$ in the planar $n \to \infty$ limit. We see that the curves approach the supergravity result for $M \to \infty$, but also for $\xi \to \infty$ at fixed $M$.\footnote{There is actually an additive difference $-2/(3M^2)$ but the ratio approaches 1.}

Connected higher-point correlators of $\Tr(\phi^2)$ can be related to $\mathcal{T}_1$ using the localization identity
\begin{equation}
\frac{\partial}{\partial(\omega^4)}
\big\langle \mathcal O(\widehat\phi)\big\rangle_{(n,M)}
={1 \over 6}\,
\big\langle \mathcal O(\widehat\phi)\,\operatorname{Tr}(\widehat\phi^2)
\big\rangle_{(n,M)}^{conn}.
\label{locID}
\end{equation}
where $\mathcal{O}$ is any gauge-invariant observable built from \(\widehat\phi=\phi/\omega\). This identity follows immediately from differentiating the localization formula for the correlator.

\paragraph{Schwinger-Dyson equations and Ward identities}

There are various useful relation between correlators that follow from the invariance of the path integral under changes of variables and/or the applications of symmetries. 
For example, invariance under a bosonic infinitesimal change of variables
\begin{equation}
X^a\longrightarrow X^a+\epsilon F^a(X).
\label{cov}
\end{equation}
is equivalent to 
\begin{equation}
0=\int dX\,
\frac{\partial}{\partial X^a}
\left(F^a\mathcal O\,e^{-S_{\omega}}\right).
\label{IBP}
\end{equation}
It will be essential for us that this relation holds for the full matrix integral, but also separately on each thimble, assuming that the boundary terms vanish in the asymptotic region of the thimble. Expanding out the relation, we get
\begin{equation}
\left\langle
\delta_F\mathcal O
+\mathcal O\,\operatorname{div}F
-\mathcal O\,\delta_F S_{\omega}
\right\rangle=0
\label{SDgen}
\end{equation}
When $F$ is constant, the middle term vanishes giving a Schwinger-Dyson equation. When the transformation \eqref{cov} corresponds to a symmetry of the action and measure, the last two terms vanish, giving a Ward identity. Similar equations hold for more general transformations involving fermions.

\subsection{One point functions}

For one-point functions of BPS operators quadratic in $X$,  $SO(3) \times SO(7)$ symmetry implies that of the operators in  (\ref{quadraticBPS}), only $\mathcal{O}_2$ can have a non-vanishing expectation value, and relates this to our localization one-point function \eqref{oneloc} by
\begin{equation}
\langle \mathcal{O}_2 \rangle =  \langle \Tr (X_3 - i X_{10})^2 \rangle  = {n M^3 \omega^2 \over 12} {\cal T}_1 \, .
\label{OneResult}
\end{equation}

\subsection{Two point functions}

It turns out that in the supergravity limit and assuming the thimble conjecture above, the two point functions of operators in the set 
(\ref{quadraticBPS}) can all be expressed in terms of our basic localization one-point function $\mathcal{T}_1$. 

We define four basic two point correlators on an $(n,M)$ thimble with a specific choice of continuation for $\omega^4$:
\begin{align}
 A &= \frac{\langle {\cal O}_{12}{\cal O}_{12}\rangle}{nM^3},
 & H_2 &= \frac{\langle {\cal O}_{45}{\cal O}_{45}\rangle}{nM^3},
 \nonumber\\
 F &= \frac{\langle {\cal O}_{3,10}{\cal O}_{3,10}\rangle}{nM^3},
 & S &= \frac{\langle {\cal O}_2{\cal O}_2\rangle_c}{nM^3}.
 \label{eq:two-point-amplitudes}
\end{align}
Here, $c$ indicates the connected part of the correlator and we suppress the label indicating the saddle and choice of thimble. The four operators in (\ref{quadraticBPS}) transform in inequivalent
irreducible representations of $SO(3)\times SO(7)$, so all correlators 
between different representations must vanish. The symmetry then gives
\begin{align}
 \frac{\langle{\cal O}_{ij}{\cal O}_{kl}\rangle_c}{nM^3}
 &= A\left(\delta_{ik}\delta_{jl}+\delta_{il}\delta_{jk}
             -\frac{2}{3}\delta_{ij}\delta_{kl}\right),\nonumber\\
 \frac{\langle{\cal O}_{pq}{\cal O}_{rs}\rangle_c}{nM^3}
 &= H_2\left(\delta_{pr}\delta_{qs}+\delta_{ps}\delta_{qr}
             -\frac{2}{7}\delta_{pq}\delta_{rs}\right),\nonumber\\
 \frac{\langle{\cal O}_{ip}{\cal O}_{jq}\rangle_c}{nM^3}
 &= F\,\delta_{ij}\delta_{pq} .
 \label{eq:two-point-tensors}
\end{align}
Supersymmetry relates the three nonsinglet amplitudes. Applying the supersymmetry Ward identity for the cases where ${\cal O}$ is the product of a quadratic BPS operator and the supersymmetric variation of another such operator, and using the additional identity (\ref{SDgen}) that arises by taking $\mathcal{O}$ to be ${\cal O}_{ip}$ and \eqref{cov} to be a rotation in the $ip$ plane (cf.~\cite[Eq.~(2.19)]{Ciceri:2026bpf}), we can show that
\begin{equation}
 A=\frac15 H_2+\frac1{20}{\cal T}_1,\qquad
 F=\frac25 H_2+\frac3{80}{\cal T}_1 .
 \label{eq:two-point-angular}
\end{equation}
A further relation follows from localization. Noting that
\begin{equation}
 \Tr(\phi^2)={\cal O}_2+{\cal O}_{33}
                   -{\cal O}_{10,10}-2i{\cal O}_{3,10}.
\end{equation}
and using (\ref{eq:two-point-tensors})
we find
\begin{equation}
 \frac{\langle[\Tr(\phi^2)]^2\rangle_c}{nM^3}
 = S+\frac43 A+\frac{12}{7}H_2-4F .
 \label{eq:two-point-projection}
\end{equation}
The left side can be related to the one-point function $\mathcal{T}_1$ by applying the localization (\ref{locID}) 
to $\Tr(\widehat\phi^2)$. This gives
\begin{equation}
 \frac{\langle[\Tr(\phi^2)]^2\rangle_c}{nM^3}
 =-\frac12 \xi\frac{\partial}{\partial\xi}{\cal T}_1
\end{equation}
where the derivative is taken with $n$ and $M$ fixed. Combining this result with (\ref{eq:two-point-angular}) determines $S$ as
\begin{equation}
 S=\frac{1}{12}{\cal T}_1-{1 \over 2} \xi\frac{\partial}{\partial\xi} {\cal T}_1-\frac{8}{21}H_2 .
 \label{eq:two-point-singlet}
\end{equation}

The remaining two-point amplitude, $H_2$ can be obtained by considering a deformation $S_{\omega} \to S_m = S_{\omega} + m \mathcal V_{\cal J}$ of the original action by an operator $\mathcal V_{\cal J}$ defined so that there is a corresponding deformation $Q_m = Q + m \Delta_{\cal J}$ of the localizing supercharge obeying 
\begin{equation}
 Q_m^2=Q^2-im{\cal J} \, , \qquad \qquad Q_m S_m = 0 \, ,
\end{equation}
where ${\cal J}=J_{45}-J_{67}$ is the generator of opposite rotations in the $45$ and
$67$ planes. With this deformation, we have
\begin{equation}
 \left.\partial_m^2\log Z_{(n,M)}(m)\right|_{m=0}
 =\langle\mathcal V_{\cal J}^2\rangle_c
 =\frac{2}{3}\,\omega^4 nM^3 H_2 .
 \label{LocDef}
\end{equation}
The last equality comes from a Ward identity for the symmetry generated by the undeformed localizing supercharge applied to the operator $\mathcal{W}_{\cal J} Q \mathcal{W}_{\cal J}$, where $\mathcal{W}_{\cal J}$ is the SUSY descendant of the bosonic half-BPS operator $\Tr(X_4^2 + X_5^2 - X_6^2 - X_7^2)$.

We can thus evaluate $H_2$ via the left side of (\ref{LocDef}) which by design is computable by localizaton. In the limit $n\to\infty$ followed by $M\to\infty$ at fixed $\xi$, we find
\begin{equation}
 \left( \xi {\partial \over \partial \xi} -1 \right )H_2=\frac38 \xi {\partial \over \partial \xi}{\cal T}_1 .
 \label{H2id}
\end{equation}
The continuum localization integral gives $H_2(\xi)/\xi\to0$ as
$\xi\to\infty$, fixing the integration constant to give
\begin{equation}
 H_2(\xi)=\frac38\left[
 \xi\int_\xi^\infty\frac{1-{\cal T}_1(s)}{s^2}\,ds
 -\bigl(1-{\cal T}_1(\xi)\bigr)\right].
 \label{eq:two-point-H7}
\end{equation}
Thus in the supergravity limit the single function ${\cal T}_1(\xi)$
determines all the connected two-point functions in
(\ref{eq:two-point-tensors}).

\subsection{Higher point functions}

For higher-point functions, we have similar identities relating various correlators, but there are additional correlators that as far as we know cannot be related directly to quantities computable by localization. In the discussion below, we will focus on two such quantities, the three-point function
\begin{equation}
H_3 = {1 \over \xi^{1 \over 2} n^{1 \over 2}  M^{11 \over 2}}\langle \mathcal{O}_{45} \mathcal{O}_{56} \mathcal{O}_{64}  \rangle
\end{equation}
and the four point function
\begin{equation}
H_4 = {1 \over \xi M^8} \langle \mathcal{O}_{45} \mathcal{O}_{56} \mathcal{O}_{67}  \mathcal{O}_{74}\rangle \; .
\end{equation}
Both are chosen so that all disconnected contributions vanish with the normalizations chosen so that these are functions only of $\xi$ that go to zero as $\xi^{1 \over 2}$ for small $\xi$ in the supergravity limit. We believe that all remaining three point functions can be computed from this one and other quantities computable by localization, while for the four point functions, there are additional independent structures that we do not consider.

\section{Supergravity calculations}
\label{sec:SupergravityCalculations}

In this section, we describe the supergravity calculation of correlators $\mathcal{T}_1$, $H_2$, $H_3$, and $H_4$ considered in the previous section, making use of the source-response dictionary that we developed above. 

The background corresponding to the $(n,M)$ saddle of the matrix model was described in detail in \cite{Najafian:2026wld}. The basic idea of the gravity calculations is the standard AdS/CFT recipe. On the matrix model side, we consider adding sources $J_a \mathcal{O}_a$ for the various quadratic BPS operators and have that the connected correlators are
\begin{equation}
\langle \mathcal{O}_1 \cdots \mathcal{O}_k \rangle_c = \left.
(-1)^{k} {\partial \over \partial J_1} \cdots {\partial \over \partial J_k} \ln Z(J) \right|_{J=0} 
\end{equation}
In the supergravity limit, we turn on asymptotic fields corresponding to the sources, determine the modification of the solution that preserves regularity in the interior, and deduce the correlators as the variation of the on-shell action:
\begin{equation}
\langle \mathcal{O}_1 \cdots \mathcal{O}_k \rangle_c^{grav} = \left.
(-1)^{k-1} {\partial \over \partial J_1} \cdots {\partial \over \partial J_k} S_{grav}(J) \right|_{J=0} = \left.(-1)^{k-1} {N \omega^2 \over 40} T_{IJ}^{1} {\partial \over \partial J_2} \cdots {\partial \over \partial J_k} h_{IJ} \right|_{J=0}
\end{equation}
where we have used the response dictionary above and taken the first operator to be $T^1_{IJ} \Tr(X^I X^J)$.

\subsection{One-point functions}

For the one-point functions, the general formula above reduces to \eqref{eq:quadrupoleDictionary}.  From \cite{Najafian:2026wld}, e.q. (3.11), the asymptotic dilaton for polarized IKKT geometries is
\begin{equation}
e^\Phi = 
{96 \pi N \over \omega^8 r^8} \left(1 + {4 q_3 \over 3 N} {7 x_i x_i - 3 x_p x_p \over r^4} + \dots \right)
\end{equation}
where $q_3$ is a multipole moment that appears in the auxiliary electrostatics problem that determines both the supergravity solutions and the saddles of the localization integral in the supergravity limit. In matrix language, \cite{Najafian:2026wld} Eqs. (6.22) and (8.25) give
\begin{equation}
q_3 = {3 \over \omega^2} \langle \Tr((X_3 - i X_{10})^2) \rangle = {M^3 n \over 4} \mathcal{T}_1
\end{equation}
so comparing with \eqref{eq:quadrupoleDictionary}, we see that the nonzero components of $h_{IJ}$ are exactly those corresponding to ${\cal O}_2$ and give the matrix model result (\ref{OneResult}).

\subsection{Two point functions}

Next, we consider the calculation of $H_2$. From our general result above, we have that 
\begin{equation}
    H_2=-\frac{\omega^2}{40M^2}
    \left.\frac{\partial h_{45}}{\partial J}\right|_{J=0}\, .
\end{equation}
for the perturbation
\begin{equation}
    2\pi\,\delta W = J\omega^2 x_4 x_5+\ldots\, .
\end{equation}
This requires a linearized calculation about the background solution. While the asymptotic perturbation involves only $W(x)$, this field couples to the metric and the two-form fields in the interior. After making use of $SO(3) \times SO(7)$ symmetry to fix the angular dependence of the fields the remaining mathematical problem is a set of coupled PDEs in the variables $\rho$ and
$z$ along with two constraint equations. We originally calculated $H_2$ by solving these equations
numerically with independent calculations on ChatGPT Astra 6.2 and Claude Fable 5.2, requiring regularity in the interior and holding the fluxes specifying the saddle fixed.

However, after deriving the exact result (\ref{H2id}) via the matrix model we searched for a simplification and found that all perturbations can be expressed in terms of a single function
$\Psi(\rho,z)$ and its first and second derivatives. In terms of
the electrostatic potential $V$ specifying the background, the
equation for $\Psi$ is
\begin{equation}
    \nabla\cdot(\rho^6 f^2\nabla\Psi)
    =\frac{\rho^5 f\partial_\rho f}{3\omega^4}\, ,\qquad
    f=\frac{1}{\rho}\partial_\rho V\, ,\qquad
    \nabla=(\partial_\rho,\partial_z)\, .
\end{equation}
Here $\Psi$ is constrained to be regular and vanish at infinity. The required asymptotic part
$h_{45}$ of the dilaton field can be read off a $1/r^8$ term in the asymptotic expansion of
$\Psi$, which is determined in terms of the electrostatics potential $V$ through our equation. By integrating the equation for $\Psi$ and applying an integration by parts identity, the desired $1/r^8$ can be shown to be related precisely to the self-energy of the charge distribution appearing in the electrostatics problem. Specifically,
\begin{equation}
    H_2=\frac{2U}{nM^3\omega^4}\, ,\qquad
    U=\frac12\int_{\rm ball}d^3x\,\sigma(x)V_{\rm ind}(x)\, ,
\end{equation}
where $\sigma$ is the charge density on the ball and $V_{\rm ind}(x)$ is the potential due to these charges and their images. 

The result (\ref{H2id}) arises from this relation by varying $\omega^4$ at fixed $n$ and
$M$. Since \(V_{\rm ind}(x)=\int d^3y\,G(x,y)\sigma(y)\), where the electrostatic Green's function is symmetric and independent of \(\omega\), we have
\begin{equation}
\int d^3x\,\sigma\,\delta V_{\rm ind}
=\int d^3x\,V_{\rm ind}\,\delta\sigma.
\end{equation}
Thus, varying \(\omega^4\) at fixed \(n\) and \(M\), we find
\begin{equation}
\delta U=\int d^3x\,V_{\rm ind}\,\delta\sigma
=-\int d^3x\,V_{\rm bg}\,\delta\sigma
=\frac34\omega^4\,\delta q_3\, ,
\end{equation}
where in the second equality we have used that the total potential is constant on the ball and the total charge is fixed, $\int V\delta\sigma=0$. Here we used $\int d^3x\,\sigma V_{\rm bg}=-3\omega^4 q_3/4$ from~\cite[Eq.~(4.2)]{Najafian:2026wld}. Using $q_3=nM^3 \mathcal{T}_1/4$ and $\xi=n/(\omega^4 M^5)$ gives
\begin{equation}
   \delta(\omega^4 H_2)=\frac38\omega^4\,\delta \mathcal{T}_1
   \qquad\Longrightarrow\qquad
   \left(\xi\frac{\partial}{\partial\xi}-1\right)H_2
   =\frac38\xi\frac{\partial \mathcal{T}_1}{\partial\xi}\, .
\end{equation}
For $\xi\to\infty$ the charge spreads out over an arbitrarily large
ball, so $H_2/\xi=2M^2U/n^2\to0$. Thus we have precisely the same
boundary condition as in section~3.2. Since the one-point functions
agree, this proves agreement for $H_2$ for all $\xi$. 

\subsection{Higher-point functions}

To calculate the three-point function $H_3$, it is simplest to work directly from the expression for the correlator as a triple derivative of the on shell action. To cubic order, we have 
\begin{equation}
S_{\rm grav}(J)\big|_{J^3}
={}\delta S[\Phi^{(3)}]+\delta^2 S[\Phi^{(1)},\Phi^{(2)}]
+\frac{1}{6}\delta^3 S[\Phi^{(1)},\Phi^{(1)},\Phi^{(1)}] \, ,
\end{equation}
where the expansion of the solution in terms of sources is
\begin{equation}
\Phi(J)=\Phi^{(0)}+\Phi^{(1)}(J)
+\Phi^{(2)}(J)+\Phi^{(3)}(J)+\cdots \, .
\end{equation}
In the expression for the action, the terms involving the third and second order perturbations vanish by the background and linearized equations of motion respectively. Thus we simply evaluate the cubic terms in
the action on three copies of the linearized solution, with
indices $45$, $56$ and $64$. This is the usual three-point Witten
diagram. There is a nonvanishing contribution for these three perturbations, allowed because their product has angular dependence coming from 
$x_4^2x_5^2x_6^2/\rho^6$, which has a nonzero integral over $S^6$. 
After doing the angular integrals analytically we have a two-dimensional
integral over $\rho$ and $z$ which we evaluate numerically. For
this we need to know $\Psi$ throughout the geometry.

For $\langle O_{45}O_{56}O_{67}O_{74}\rangle$, a direct calculation
would involve a Witten diagram with a quartic vertex and exchange
diagrams with two cubic vertices. The calculation is simplified by using a Ward identity to relate $H_4$
to a linear combination of four-point functions of the antisymmetric BPS descendant 
operators $\Tr(X_p[X_q,X_r]+ {\rm fermions})$ and certain two- and three-point functions related to $H_2$ and $H_3$. In the antisymmetric operator four point function combination, there is no quartic vertex contributing and all the scalar exchanges cancel in the exchange diagrams, leaving only exchanges involving a tensor mode of the metric or modes of the two-form fields. To compute the exchange diagrams, we can solve a
linear equation in $\rho$ and $z$ with a bulk source quadratic in the
first-order perturbations and no additional source at infinity, then integrate the solution against another source quadratic in the perturbations.

The results for two, three, and four point functions are shown in Figure~\ref{fig:threefour}. For small $\xi$, the radius of
the ball in the auxiliary electrostatics problem becomes small compared to its distance from the plane and
we can do the integrals analytically. Defining
$c_k=\lim_{\xi\to0}H_k/\sqrt{\xi}$, we find
\begin{equation}
    c_2=\sqrt{2}\, ,\qquad
    c_3=\frac{3\sqrt{6}}{2}\log(2+\sqrt{3})\, ,\qquad
    c_4=\frac{81\sqrt{2}-15c_3}{2}\, .
\end{equation}

\section{Improved perturbation theory}
\label{sec:ImprovedPerturbationTheory}

One of our main motivations for studying the polarized IKKT matrix model was the hope that the theory might be simple enough to allow direct calculations for unprotected quantities on the matrix model side that could be matched with supergravity predictions giving a direct dynamical test of a holographic correspondence. 

As usual, the main obstacle is that the regime of validity of supergravity is a strong coupling regime in the matrix model. As we showed in \cite{Najafian:2026wld}, supergravity requires $n \gg M^3 \gg 1$ for $\xi$ of order 1. For perturbation theory around the $(n,M)$ saddle, $1/n$ suppresses the topological expansion while $\lambda = \xi M^4$ is the analogue of the 't Hooft coupling, so the standard supergravity limit is to take $n$ to $\infty$ at fixed $M$ and $\xi$ and then $M$ large at fixed $\xi$ (recalling that $\xi$ ultimately becomes a parameter).

We initially explored bootstrap methods and Monte Carlo simulation (following \cite{Chou:2025rwy,Najafian:2026wld}). In the Monte Carlo analysis, we could obtain reliable results for $N$ up to 16 (e.g. $n=8, M=2$) but at these values, the simulation struggled above $\xi = 0.001$ (since the potential becomes flatter for larger $\xi$ so we were restricted to $\lambda < 0.02$). Similarly, attempting a truncated planar Schwinger-Dyson analysis, we could only obtain reliable results for small values of $\lambda$. 

\begin{figure}
    \centering
    \includegraphics[width=0.8\linewidth]{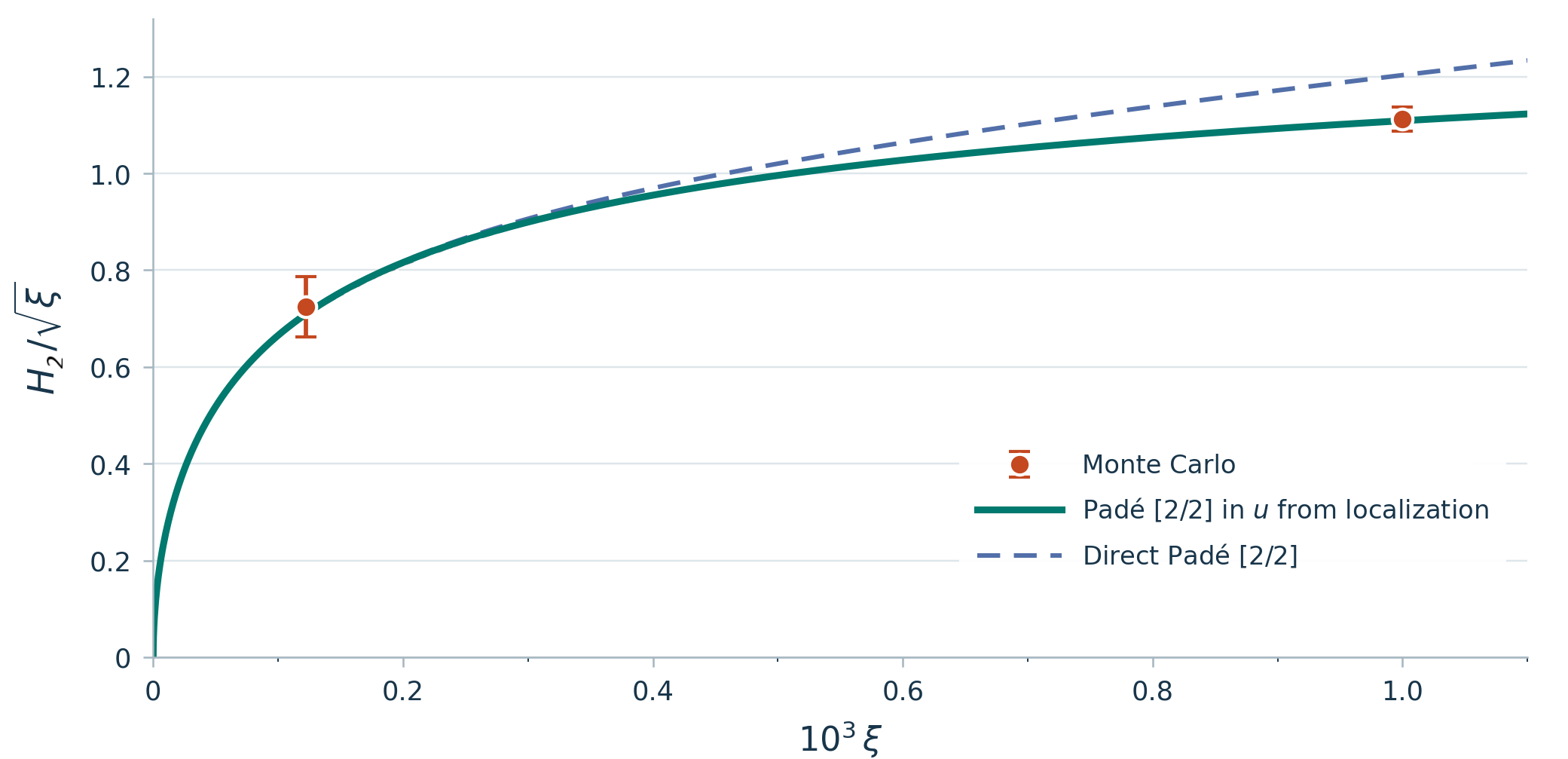}
    \caption{Original comparison of Monte-Carlo results to five-loop perturbative results for two-point function $H_2$ at $n=8,M=2$. The perturbative curves are the [2/2] Pad\'e approximation in the original coupling and in the physical coupling $u$ defined in terms of the width of the distrubution of moduli in the localization integral.}
    \label{fig:MCcompare}
\end{figure}

As a check for the Monte Carlo analysis, we asked ChatGPT Astra 6.2/6.3 to do some perturbative calculations.\footnote{The specific prompt was, ``I'd like to plot those two data points against a curve based on perturbation theory (still at n=8,M=2). Could you work out the perturbative result to whatever order you think is practical (e.g. with less than an hour of work), using any improvement techniques you can think of?''.} After the initial prompt, GPT Astra 6.2 completed a five-loop calculation of the two-point function $H_2$ (this was prior to our understanding the exact localization result for this quantity), producing the graph in Figure \ref{fig:MCcompare} that accurately reproduced our best Monte Carlo results for $N=16$. The curve reproducing Monte Carlo made use of two key improvements over standard perturbation theory. 

First is the idea of a Pad\'e approximation.\footnote{For a related use of Pad\'e approximants to continue perturbative
results for planar two-point functions obtained by localization,
see~\cite[Sec.~5.1.1]{Beccaria:2021Pade}.} Given an $n$th order perturbative series $p_n(x)$, the $[m/n-m]$ Pad\'e approximation is a rational function $[m/n]_p(x) = n_m(x)/d_{n-m}(x)$ with an $m$th order numerator and an $n-m$th order denominator chosen so that $d_{n-m}(0)=1$ the expansion of $[m/n]_p(x)$ matches $p_n(x)$ up to $n$th order \cite{Baker:1996Pade}. Pad\'e approximations are known to be an improvement over the bare perturbative expansion in many situations. In particular, they can produce reliable results past the radius of convergence of the bare power series. 

The Pad\'e approximation has a certain degree of arbitrariness: a redefinition $x \to q(x)$ of the coupling gives different results for the Pad\'e functions. The second key insight is to make use of a physically defined coupling (as in e.g. \cite{Grunberg:1984Effective}). We choose a specific physical quantity that can be computed via localization at all couplings. In the localization integral for the partition function, we have $n$ moduli $\rho_\alpha$; taking these quantities each with multiplicity $M$ gives the set of the eigenvalues of $X_{10}/\omega$ after the localization deformation. We define a coupling $u$ by comparing the width of the distribution of these eigenvalues to its weak coupling value:\footnote{In terms of the original matrix integral, we have $f = (M^2(1-\mathcal{T}_{1,M})-1)/(36 \lambda )$}
\begin{equation}
 f_M(\lambda)=\lim_{n \to \infty} \frac{1}{3n \lambda}\left\langle\sum_\alpha\rho_\alpha^2\right\rangle,\qquad
 u=1-f_M(\lambda).
 \label{width}
\end{equation}
This has the property that $u \to 0$ for $\lambda \to 0$ and $u \to 1$ for $\lambda \to \infty$.

The successful green/blue curve in Figure \ref{fig:MCcompare} is defined by the following procedure:
\begin{enumerate}
    \item Computing perturbatively $P(\lambda) = H_2/(M^2 \xi)$ and $u(\lambda)$ for fixed $M$ to some order $K$ in $\lambda$, restricting to planar diagrams to obtain the large $n$ limit.
    \item Use these expansions to determine the coefficients in the expansion of $P$ in terms of $u$. 
    \item Define the $[l/k]$ Pad\'e approximation as
    \begin{equation}
\frac{\widehat H_{2,M}}{\sqrt{\xi}}
=
\sqrt{\lambda}\,f^{loc}_M(\lambda)
[l/k]_{P/f,u}(u_{\rm loc}).
\label{H2Pade}
    \end{equation}
    where $u_{\rm loc}(\lambda)$ and $f^{loc}_M(\lambda)$ are obtained through direct localization calculations.
\end{enumerate}
We typically use the diagonal or near diagonal Pad\'e approximations with $l \approx k$, avoiding those with a pole in the denominator over the displayed range of couplings.

\subsection{Two-point functions}

The quantity $H_2$ turned out to be computable exactly via localization, as we have described in section 3.2. Via localization calculations, we can extract the perturbative coefficients in $P(\lambda)$ and $u(\lambda)$ to essentially arbitrary order at fixed $M$. Thus, it is possible to directly investigate how well the Pad\'e expressions (\ref{H2Pade}) match with the exact answer for various perturbative orders. We examined results for $M$ up to 256 and perturbative order up to 128. 

We find the following results:
\begin{itemize}
    \item The bare perturbative series appears to have a finite radius of convergence $\lambda \approx 0.0015$, depending very weakly on $M$.\footnote{An analytic analysis by Astra suggests the radius of convergence $R_M=R_\infty-\frac{4R_\infty^2}{3M^4} +O(M^{-6})$ with $R_\infty\simeq0.00141934507681$.}
Bare perturbation theory is not useful above this $\lambda$.
    \item Using the exact localization result, we find that the matrix model calculation approaches the supergravity result (i.e the ratio goes to 1) for large $\lambda$ {\it for any $M$}. Thus, for large $\xi$, we expect agreement with supergravity even for $M=1$.\footnote{Astra claims the analytic result \begin{equation}
\frac{H_{2,M}-H_2^{\rm SUGRA}}{\sqrt{\xi}}
=-\frac{1}{24\lambda^{1/2}}
+\frac{\zeta(3)}{24\cdot5^{1/5}\pi^{16/5}M^{1/5}\lambda^{7/10}}
-\frac{\zeta(3)M^{3/5}}{16\cdot5^{2/5}\pi^{22/5}\lambda^{9/10}}
+o(\lambda^{-9/10}) \; .
\end{equation} }
\end{itemize}

\begin{figure}
    \centering
\includegraphics[width=0.8\linewidth]{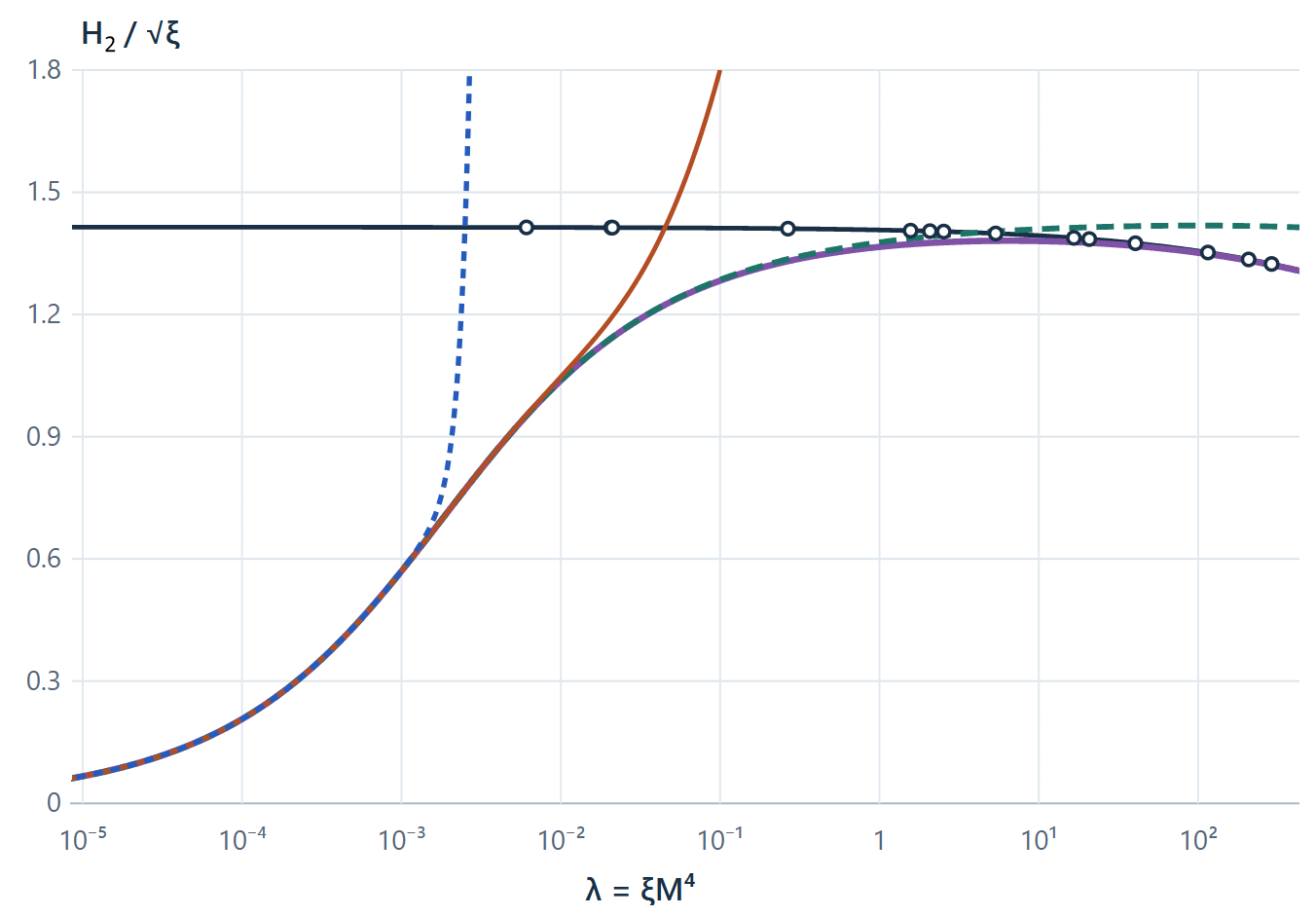}
    \caption{Comparison of sixth-order bare perturbation theory (dashed blue), the $[3/3]$ Padé approximant in the original coupling (orange), the width-based $[4/2]$ Padé approximant of \eqref{H2Pade} (dashed green), exact localization (purple), and supergravity (dark blue with open circles) for the planar two-point function $H_2$ at $M=12$.}
    \label{fig:barePade}
\end{figure}

Figure \ref{fig:barePade} shows how bare perturbation theory, a Pad\'e approximation in the original coupling, and a Pad\'e approximation using the physical coupling compare. We see that the standard Pad\'e improves the result by an order of magnitude, but Pad\'e in the physical coupling improves the result by two additional orders of magnitude, bringing us to the $\lambda > 1$ range where the localization calculation is close to the supergravity result.

\begin{figure}
    \centering
\includegraphics[width=0.8\linewidth]{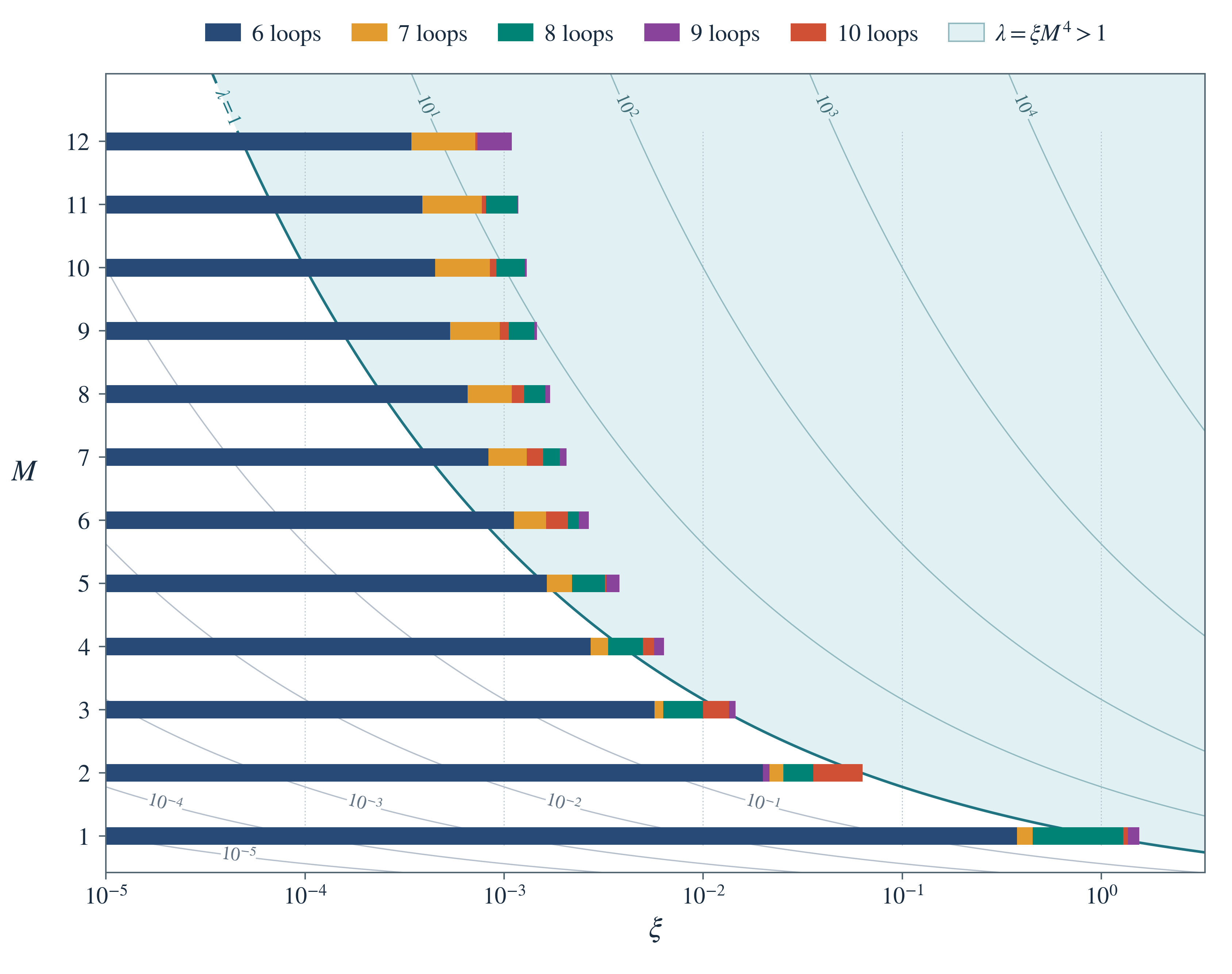}
    \caption{The shaded bar for a given $M$ and a given loop order shows the range of $\xi$ over which two different near-diagonal Pad\'e approximations to $H_2$ agree with the exact localization results within $2 \%$. The shaded region represents the $\lambda > 1$ range of $\xi$ for a given $M$ where agreement with supergravity can be expected.}
    \label{fig:Loops1to12}
\end{figure}

Figure \ref{fig:Loops1to12} shows the range of $\xi$ and $\lambda$ over which improved perturbative calculations of various orders agree with the localization results to within $2\%$ for $M = 1,\dots,12$. The key point is that these loop orders are actually feasible to perform in a direct perturbative calculation for the polarized IKKT matrix model\footnote{Specifically, with a standard desktop computer, we have been able to perform calculations of various correlators at 7 loop order for $M \le 12$ at 8 loop order for $M \le 6$, at 9 loop order for $M \le 4$ and to 11 (or more) loops for $M=1$.} and that the regions of validity extend well into the $\lambda > 1$ region. So for quantities (e.g. $H_3$ and $H_4$) where we do not have a localization calculation, we can perform direct diagrammatic calculations and expect that the results should agree with supergravity in the same parameter regions where they agree for $H_2$. We will give the results of these perturbative calculations in the next section.

\begin{figure}
    \centering
    \includegraphics[width=0.8\linewidth]{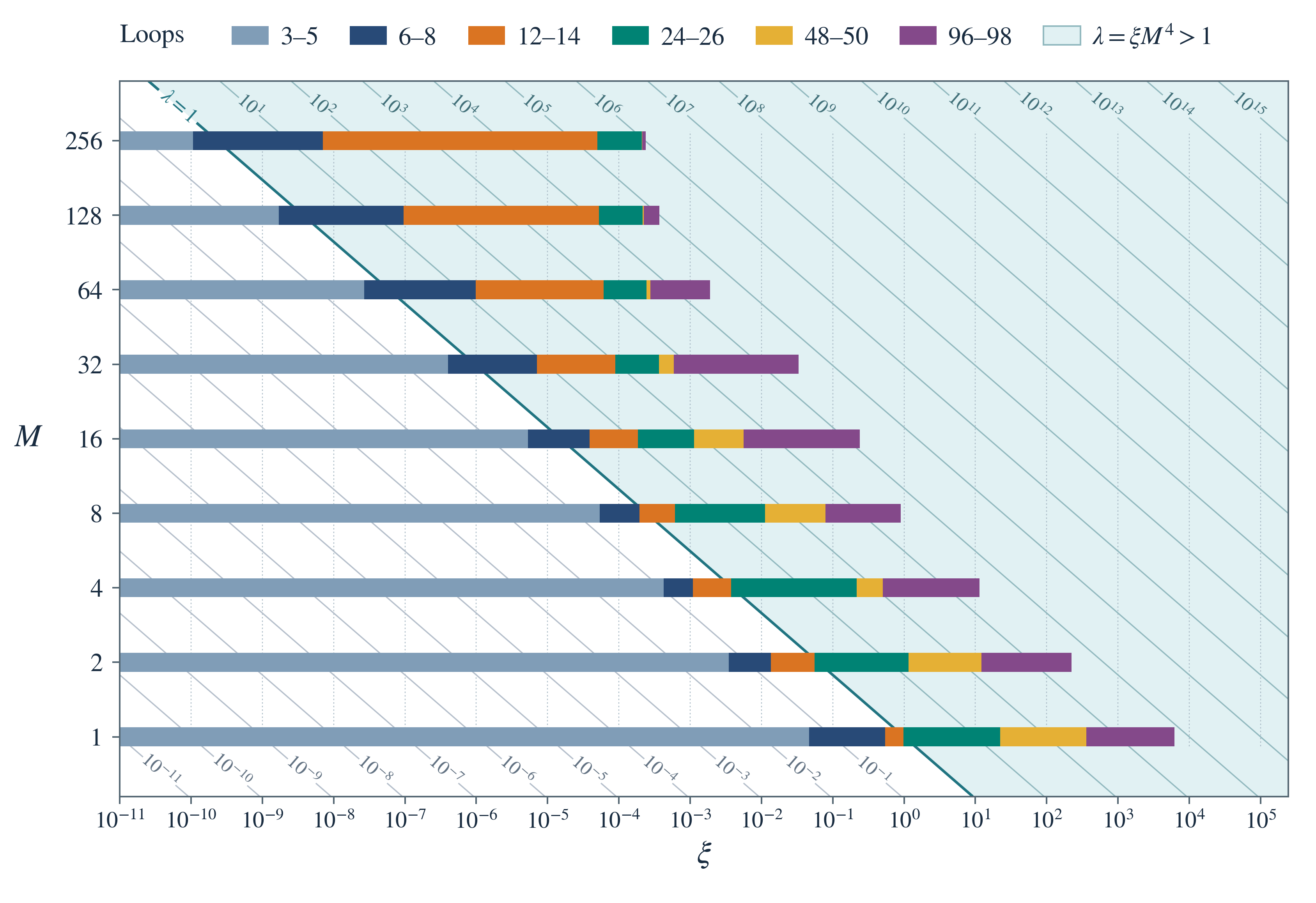}
    \caption{The shaded bar for a give $M$ and a given loop order range shows the range of $\xi$ over which a near-diagonal Pad\'e approximation to $H_2$ agree with the exact localization results within $1 \%$. The shaded region represents the $\lambda > 1$ range of $\xi$ for a given $M$ where agreement with supergravity can be expected.}
    \label{fig:highloop}
\end{figure}

The extension of perturbation theory analysis to larger $M$ and larger loop orders is shown in Figure \ref{fig:highloop}. The results suggest that with high-enough order perturbation theory, there is a perturbative matrix model calculation that should match supergravity for any $\xi$.

\subsection{Higher-point functions}

We now apply our improved perturbation theory methods to the calculation of the three and four point functions $H_3$ and $H_4$. In each case, we calculate to 7 loop order for $M \le 12$, at 8 loop order for $M \le 6$ (and $M=7,8$ for three point functions), at 9 loop order for $M \le 4$ and to 11  loops for $M=1$. 

In this case, when passing to the Pad\'e approximant, we expand $H_{3}/H_{2}$ or $H_{4}/H_{2}$ in the physical coupling and replace with the Pad\'e function, multiplying the final result by $H_2$:
\begin{equation}
H_{3,4}^{\rm est}(\xi)=H_2^{\rm loc}(\xi)\,
   [L/K]_{\mathcal R_{3,4},u}\!\left(u_{\rm loc}(\xi)\right),
\qquad \mathcal R_{3,4}=\frac{H_{3,4}}{H_2}.
\end{equation}

The full results for the three and four point functions are shown in Figure \ref{fig:threefour}. For small $\xi$, the two results differ as expected, since while we expect the perturbation theory calculations to be valid here, validity of supergravity requires $\lambda = \xi M^4$ significantly larger than 1. Also at fixed $M$ for large $\xi$, we again don't expect agreement, since the perturbative results are expected to fail. 

However, the matrix model curves show striking agreement with supergravity for intermediate values of $\xi$ ($\lambda > 1$ but not too large). An interesting feature is that the supergravity result appears to be an envelope function for these curves, i.e. it is close to the maximum over $M$ of the curves. A plausible explanation is that the exact matrix model results are actually monotonically increasing in $M$ limiting to the supergravity results, and that (as we observed for $H_2$) the matrix model results agree with supergravity for large $\lambda = \xi M^4$ regardless of $M$.

To investigate the match with supergravity in more quantitative detail, we can restrict to the region where we expect a match with supergravity based on the $H_2$ results. Using the seven loop calculations of $H_2$ for various $M$, we find the range of $\xi$ where the width-based Pad\'e for the $H_2$ calculation agrees with the exact localization result within $2 \%$ {\it and} the localization result for $H_2$ agrees with supergravity within $2 \%$. We then evaluate the seven loop three-point function and four point function for these values of $M$ and $\xi$.

\begin{figure}
    \centering
    \includegraphics[width=0.7\linewidth]{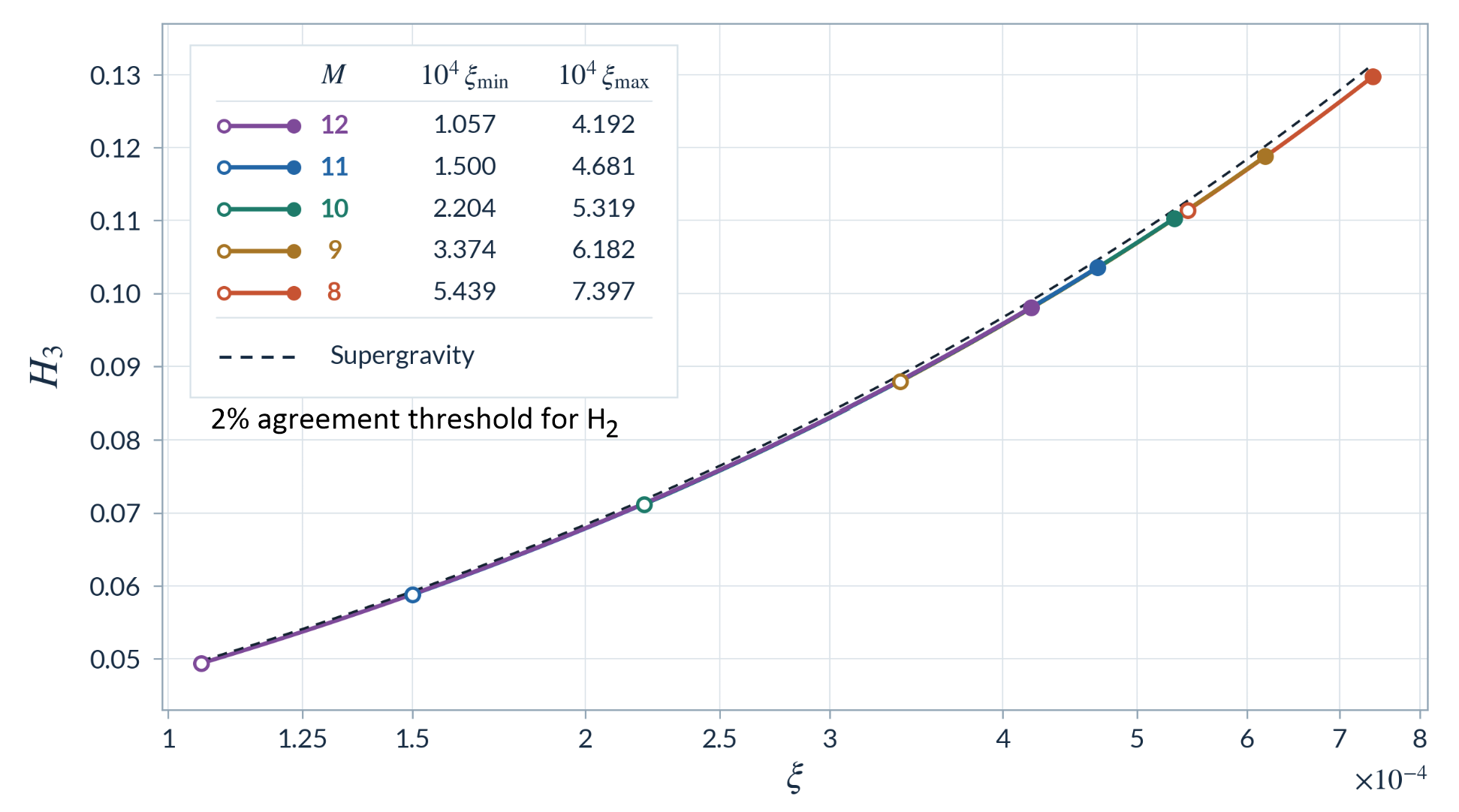}
    \caption{Seven loop matrix model vs supergravity calculations for the three point function $H_3$ vs $\xi$ at various $M$. For each $M$, we restrict to  to ranges of $\xi$ where the $H_2$ perturbative results match the exact localization calculation within $2\%$ and the localization calculation matches gravity within $2\%$.}
    \label{fig:H32percent}
\end{figure}

\begin{figure}
    \centering
    \includegraphics[width=0.7\linewidth]{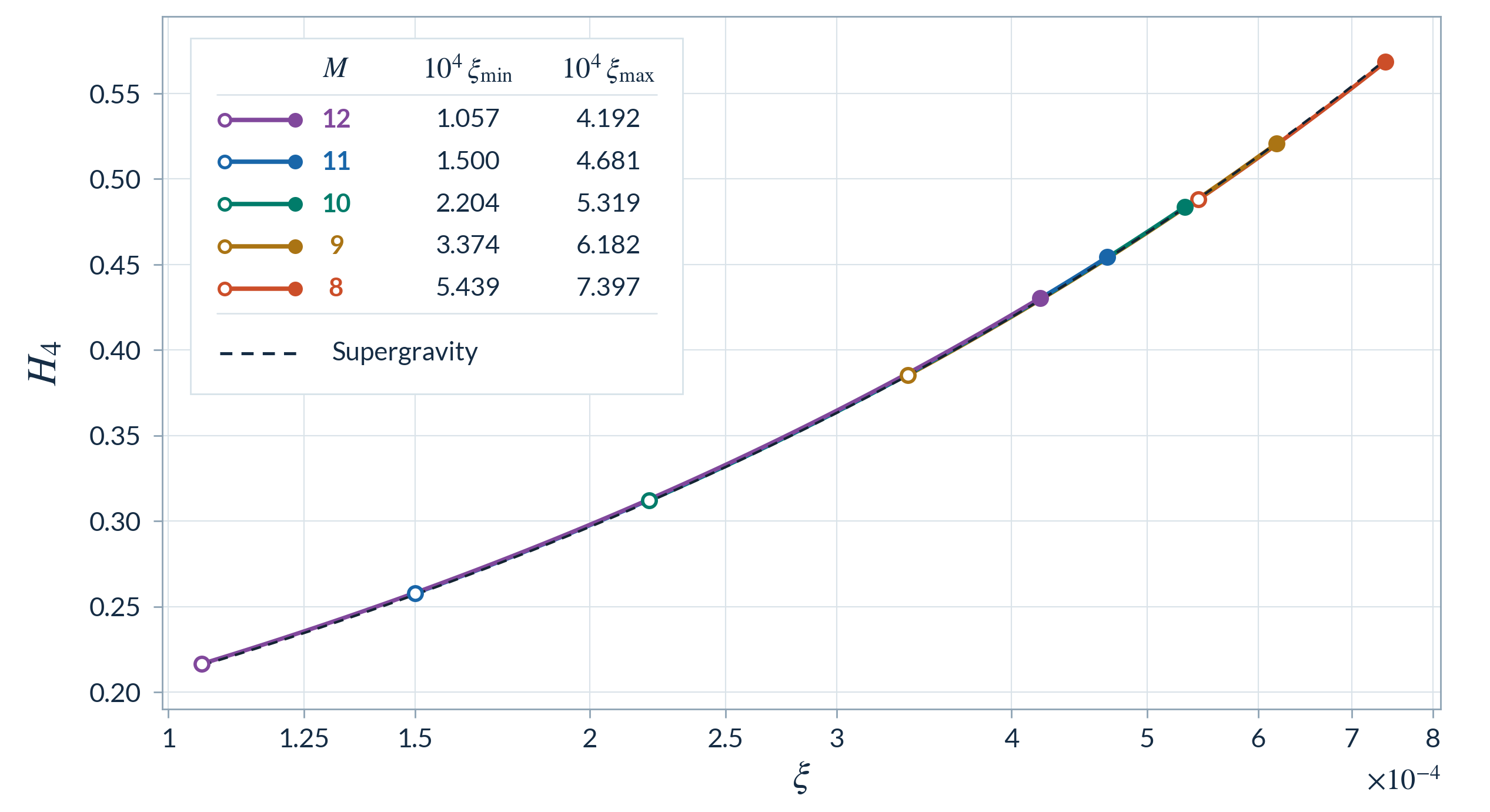}
    \caption{Seven loop matrix model (physical coupling Pad\'e) vs supergravity for the four point function $H_4$ vs $\xi$ at various $M$. For each $M$, we restrict to ranges of $\xi$ where the $H_2$ perturbative results match the exact localization calculation within $2\%$ and the localization calculation matches gravity within $2\%$.}
    \label{fig:H42percent}
\end{figure}

For both the three-point functions (Figure \ref{fig:H32percent}) and the four-point functions (Figure \ref{fig:H42percent}), the agreement with supergravity is even better than our $2\%$ threshold, with a maximum discrepancy over the range of $1.27\%$ for the three-point function and $0.433\%$ for the four-point function.

\section{$\alpha'$ corrections}
\label{sec:AlphaPrime}

The observed deviation of the finite $M$ matrix model predictions from the supergravity results is expected, and already seen in the exact results for the one and two point functions at finite $M$. The validity of supergravity requires $\lambda = \xi M^4 \gg 1$ or $\xi \gg 1/M^4$ so smaller $M$ values require larger $\xi$ values for good agreement. As $\lambda$ decreases to smaller values, we expect that $\alpha'$ corrections to the supergravity action become increasingly important. 

Very recently, the paper \cite{Herderschee:2026aub} computed the full set of leading bosonic $\alpha'$ corrections to the type II supergravity actions coming from type II string theory. Thus, it is interesting to determine the corrections to our supergravity results that these provide in order to see if they improve the agreement with the finite $M$ matrix model calculations as we move to smaller $\lambda$.

Using the type IIB corrections (at order $(\alpha')^3$) GPT Astra 6.3 computed leading corrections to the supergravity results for the three and four point functions. Since the two-derivative action is stationary on the classical solution at fixed sources, the leading string correction to the generating function can be obtained simply by evaluating the eight-derivative part of the action on the uncorrected, source-dependent supergravity solution. The dominant contributions in the small-\(\xi\) limit come from the region near the conducting ball, where the geometry reduces to that associated with an isolated stack of D1-branes. The two-derivative equations were solved perturbatively in the sources through fourth order and the resulting corrections to the action were numerically evaluated, extracting the coefficients of \(\mathrm{Tr}(J^3)\) and \(\mathrm{Tr}(J^4)\) to obtain the corrections to the three- and four-point functions. These take the form (for $k=3,4$) 
\begin{equation}
H_{k,M}(\xi)=H_k^{\rm SUGRA}(\xi)
+\frac{a_k(\xi)}{M^3}+\cdots,
\end{equation}
where the dots indicate higher inverse powers of $M$. For $a_k(\xi)$ the leading correction at small $\xi$ was found to be
\begin{equation}
\begin{aligned}
a_3^{\rm D1}(\xi)&\simeq-0.03767078914\,\xi^{-1/4},\\[4pt]
a_4^{\rm D1}(\xi)&\simeq-0.13743468037\,\xi^{-1/4}.
\end{aligned}
\end{equation}
In terms of \(\lambda=M^4\xi\), the small $\xi$ prediction is 
\begin{equation}
\begin{aligned}
\frac{H_3}{\sqrt{\xi}}
&\sim 4.83881229
-\frac{0.03767079}{\lambda^{3/4}}+\cdots,\\[5pt]
\frac{H_4}{\sqrt{\xi}}
&\sim 20.98455710
-\frac{0.13743468}{\lambda^{3/4}}+\cdots.
\end{aligned}
\end{equation}
We have not yet computed the corrections or the full $\xi$-dependence.

\begin{figure}
    \centering
\includegraphics[width=0.8\linewidth]{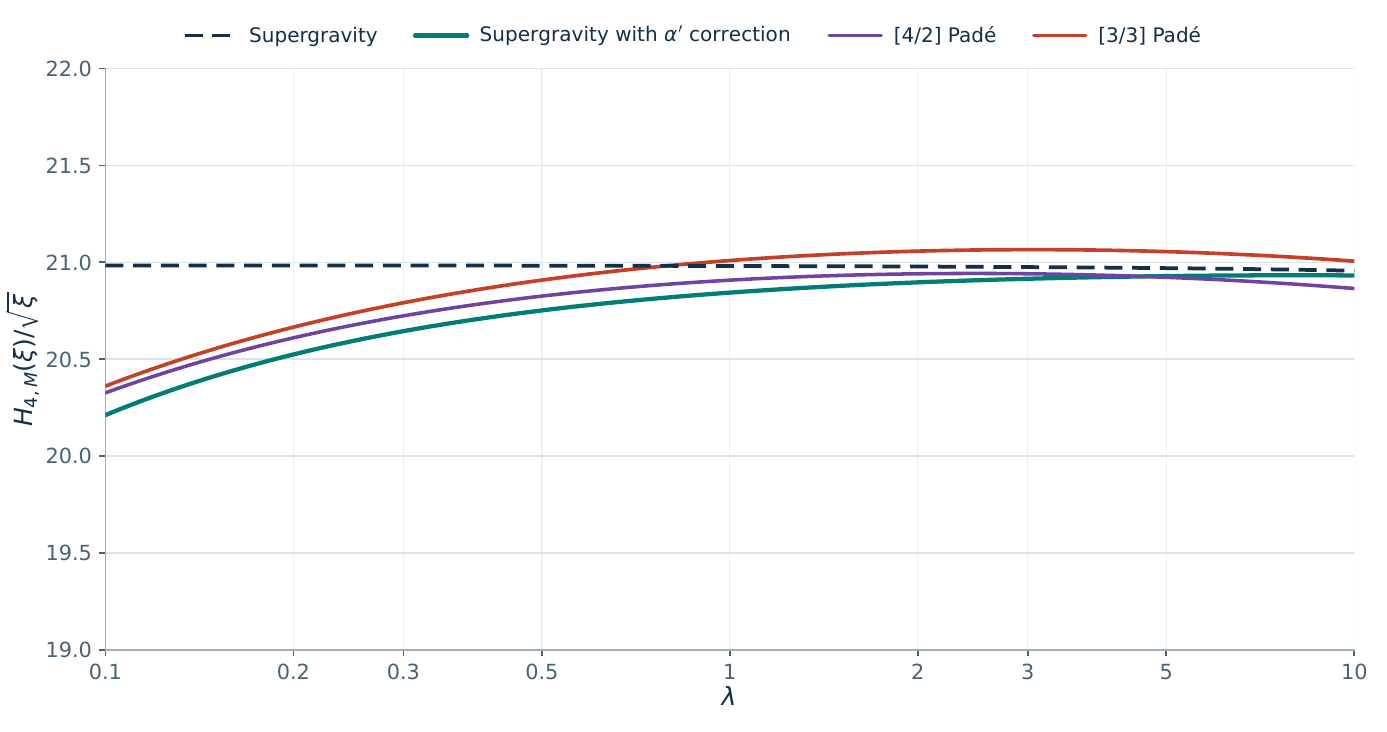}
    \caption{Comparison of four-point function $H_4 /\sqrt{\xi}$ computed in supergravity with the leading $\alpha'$ correction to physical coupling based Pad\'e approximations at seven loops. The vertical axis is zoomed in to a small range to show the differences between the graphs, which are at most $0.8\%$.}
    \label{fig:alphaprime}
\end{figure}

Figure \ref{fig:alphaprime} shows that with this first $\alpha'$ correction included, the finite $M$ perturbative results indeed match better with gravity predictions as we move to $\lambda$ values below 1. Indeed, the agreement with gravity (using the $[4/2]$ approximant) is within $0.57\%$ for the range $\lambda = 1/10$ to $\lambda = 10$ and within one percent for the range from $\lambda = 1/20$ to $\lambda = 20$. For the $[3/3]$ approximant, the agreement over the $\lambda = 1/10$ to $\lambda = 10$ range is within $0.8\%$.

\section{Discussion}
\label{sec:Discussion}

We have seen that improved perturbation theory for the polarized IKKT matrix model is rather shockingly effective; we initially only undertook the perturbative calculations in order to check Monte Carlo algorithms at small values of the coupling.

This brings up two obvious questions. First, it would be nice to understand better the analytic structure of ratios of matrix model correlators to see whether there is a direct explanation for the effectiveness of the Pad\'e approximations. For a discussion of convergence theorems for Pad\'e approximants, see~\cite[Chap.~6]{Baker:1996Pade}. Second, it would be interesting to explore whether these perturbative methods are effective for other models, including the BMN / plane-wave matrix model \cite{Berenstein_2002},\footnote{In the BMN model, a Pad\'e approximation to the three-loop
large-mass expansion has already been used to estimate the
transition temperature~\cite{Asano:2018BMN}.} other multi-matrix models, ${\mathcal N}=4$ on $S^3$, or Yang-Mills theory on $S^3$.

We also believe that the polarized IKKT model is a good arena for a proof of some version of the AdS/CFT correspondence. In particular, since the matrix model observables are now defined via the integral of an entire function on a well-defined contour, it should be possible to formulate the supergravity limit of the correspondence as a precisely defined mathematical conjecture. Given the current half-life of mathematical conjectures, this seems like a valuable exercise.


\section*{Acknowledgements}
We thank Jaume Gomis and Pedro Vieira for useful comments. This work is supported in part by the Natural Sciences and Engineering Research Council of Canada (NSERC) and the Simons Foundation via a Simons Investigator Award.
We have made significant use of AI during this project. ChatGPT, Astra 6.2 and 6.3 and Claude Fable 6.2 performed the majority of calculations and checks on these calculations. 
The main perturbation theory improvement was also suggested by Astra. The project was fully directed by the authors and the full text of the paper was written by the authors. 

\appendix

\section{From the thimbles to the original contour}
\label{app:OriginalContour}

\begin{figure}[t]
\centering
\includegraphics[width=0.9\linewidth]{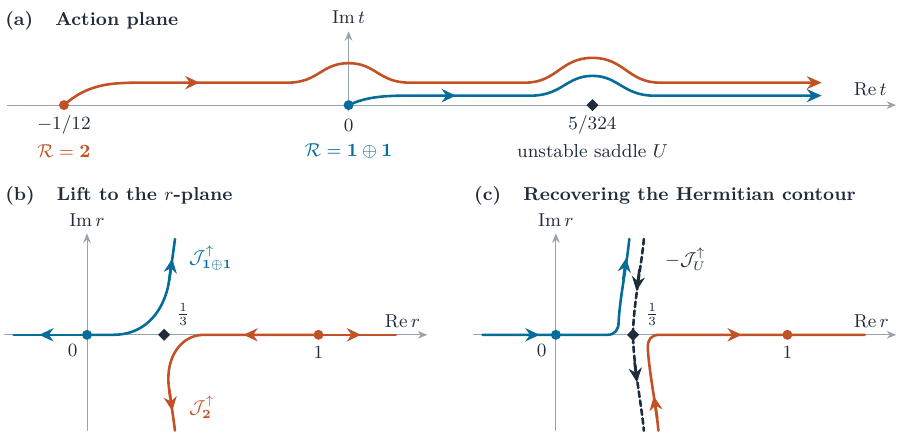}
\caption{Thimbles for $N=2$ (schematic).
(a) In the action plane $V = t$, both paths pass above $t_U=5/324$.
(b) On the slice $Y_i=rL_i$, $Y_p=0$, the branches approaching $U$ turn in opposite directions since $t_U-t\simeq (r-1/3)^2/3$. Arrows in (a) and (b) follow the continuation from each minimum. The alternative prescription that goes below the unstable saddle in the action plane reflects the paths across the respective real axes.
(c) Arrows now indicate integration orientations. As the detour shrinks, subtracting the upward-oriented thimble of $U$ cancels the nonreal branches (drawn slightly apart), leaving $r\in\mathbb R$.}
\label{fig:IntegrationContours}
\end{figure}

In this Appendix, we discuss how the contributions associated with the different minima are related to the original integral over all Hermitian matrices defining the polarized IKKT model. Let us consider the example of $N=2$ to explore this, illustrated in Figure~\ref{fig:IntegrationContours}. On the slice $Y_i=rL_i$, $Y_p=0$, where the $L_i$ are the generators in the two-dimensional irreducible representation, we find the two minima associated with $\mathcal R=\mathbf{1} \oplus \mathbf{1}$ and $\mathcal R = \mathbf{2}$ at $r=0$ and $r=1$, respectively, and an unstable saddle $U$ at $r=1/3$. As we increase $t$, the two surfaces of constant action surrounding the minima join at this saddle.

In defining the two thimbles we went around the corresponding critical value in the complex $t$-plane with the $\uparrow$ prescription, continuing each surface separately. As illustrated in panels (a) and (b), going above the critical value in both cases results in the two contours departing from the real $r$-axis in opposite directions. We can now see that adding up the two thimbles does not give back the original Hermitian contour: to cancel the portions of the contours that extend into the complex $r$-plane, we have to include a third thimble, associated with the unstable saddle, as shown in panel (c). The sign with which it enters depends on which way we went around the critical value.

We can make a similar argument at any finite $N$. The important observation is that, as long as we do not encounter a stationary point on the Hermitian contour, we can simply follow the Hermitian surfaces of constant action as we vary $t$. To compare the sum of the thimbles with the Hermitian contour we therefore need only understand what happens near the stationary points. In \cite{Github}, we show that the Hermitian contour is the sum of the thimbles of the supersymmetric minima, each with coefficient one, plus contributions from the remaining Hermitian stationary points, all of which are unstable.\footnote{More precisely, we associate one contribution with each connected component of the set of Hermitian stationary points.}

For the partition function and the (unnormalized) protected correlators in \eqref{eq:thimble-localization}, the agreement with localization already implies that the contributions from the unstable saddles must add up to zero. But we can actually say more in that case: since each of these saddles breaks the supersymmetry used in the localization calculation, we can use a Ward identity to show that their contributions vanish separately (see \cite{Github}). For more general observables they can be nonzero, as discussed before.

\bibliography{refs.bib}

\end{document}